\documentclass[twocolumn,
preprintnumbers,prl,
superscriptaddress
]{revtex4-1}

\usepackage{amsmath,amssymb}
\usepackage[usenames,dvipsnames,svgnames,table]{xcolor}
\usepackage[colorlinks,citecolor=FireBrick,linkcolor=FireBrick,urlcolor=FireBrick,linktocpage]{hyperref}
\usepackage{graphicx}
\usepackage{times}
\usepackage{braket}
\usepackage{mathtools}
\usepackage{tikz}
\usetikzlibrary {decorations.pathmorphing}

\usepackage{mathrsfs}
\usetikzlibrary{arrows}
\usetikzlibrary{calc,decorations.markings,decorations.pathreplacing,shapes.misc}
\tikzset{
  gemR/.style={red, line width=0.9pt},
  gemG/.style={green!60!black, line width=0.9pt, dashed},
  gemB/.style={blue, line width=0.9pt, decorate, decoration={snake, amplitude=0.5pt, segment length=5pt}},
  gemb/.style={circle, fill=black, inner sep=1.6pt},
  gemw/.style={circle, draw=black, fill=white, inner sep=1.6pt},
}
\tikzset{
  bond/.style={line width=0.8pt, postaction={decorate, decoration={markings, mark=at position 0.55 with {\arrow[scale=0.7]{>}}}}},
  bond at/.style={line width=0.8pt, postaction={decorate, decoration={markings, mark=at position #1 with {\arrow[scale=0.7]{>}}}}},
  bare/.style={line width=0.8pt},
  tens/.style={circle, fill=black, inner sep=0pt, minimum size=4pt},
  fp/.style={rectangle, fill=orange!85!black, inner sep=0pt, minimum size=4.2pt},
  ins/.style={circle, fill=violet, inner sep=0pt, minimum size=3.6pt},
  mpsdiag/.style={baseline={([yshift=-0.5ex]current bounding box.center)}, scale=0.7, every node/.style={font=\footnotesize}, every label/.style={font=\footnotesize}},
}
\newcommand{\mpscap}[2][-1]{\draw[bond at=0.3] (#1,0) -- (0.6,0); \draw[bare] (0.6,0) arc (-90:90:0.55); \draw[bond at=0.7] (0.6,1.1) -- (#1,1.1); \node[fp,label={right:$#2$}] at (1.15,0.55) {};}
\newcommand{\mpscup}[2][1]{\draw[bond at=0.3] (#1,1.1) -- (-0.6,1.1); \draw[bare] (-0.6,1.1) arc (90:270:0.55); \draw[bond at=0.7] (-0.6,0) -- (#1,0); \node[fp,label={left:$#2$}] at (-1.15,0.55) {};}
\newcommand{\mpsrung}[1]{\draw[bond] (0,1.1) -- (0,0); \node[tens,label={[label distance=-2pt]below #1:$A$}] at (0,0) {}; \node[tens,label={[label distance=-2pt]above #1:$A^\dagger$}] at (0,1.1) {};}

\usepackage{dsfont}
\usepackage{amsfonts}
\usepackage{amsmath,amssymb}
\usepackage{physics}
\usepackage{amsthm}
\usepackage{setspace}
\usepackage{relsize}
\usepackage{todonotes}
\usepackage{xpatch}

\newtheorem{theorem}{Theorem}

\newcommand{\CH}{\mathcal{H}}

\newcommand{\CT}{\mathcal{T}}

\newcommand{\CZ}{\mathcal{Z}}

\newcommand{\CR}{\mathcal{R}}
\newcommand{\Dd}{\{0..d\}}   

\newcommand{\DZ}{\mathds{Z}}

\newcommand{\s}{\sigma}
\newcommand{\be}{\begin{equation}}
\newcommand{\ee}{\end{equation}}
\newcommand{\bea}{\begin{eqnarray}}
\newcommand{\eea}{\end{eqnarray}}
\newcommand{\p}{\partial}

\newcommand{\R}{{\color{red} R}}
\newcommand{\G}{{\color{green!60!black} G}}
\newcommand{\B}{{\color{blue} B}}

\begin{document}

\setcounter{secnumdepth}{3}

\title{Symmetry-protected multipartite entanglement detects SPTs}

\author{Michele Del Zotto}
\affiliation{Mathematics Institute, Uppsala University,
Box 480, SE-75106 Uppsala, Sweden}
\affiliation{Department of Physics and Astronomy, Uppsala University,
Box 516, SE-75120 Uppsala, Sweden}
\affiliation{Center for Geometry and Physics, Uppsala University,
Box 516, SE-75120 Uppsala, Sweden}
\author{Abhijit Gadde}
\affiliation{Department of Theoretical Physics, Tata Institute of Fundamental Research, Mumbai 400005, India}
\author{Pavel Putrov}
\affiliation{The Abdus Salam International Centre for Theoretical Physics,
Strada Costiera 11, 34151 Trieste, Italy}
\author{Rajath Radhakrishnan}
\affiliation{Mathematical Institute, University of Oxford,
Andrew Wiles Building, Woodstock Road, Oxford, OX2 6GG, UK}


\begin{abstract}

The ground state of a symmetry-protected topological (SPT) phase carries no long-range entanglement, yet it is not trivial. In this paper we identify what it carries instead: symmetry-protected genuine multipartite entanglement, which cannot be assembled from fewer parties respecting the global symmetry. We detect it by the ratio of a replica multi-invariant with and without symmetry insertions. For 1+1d $G$-SPTs with $G$ any finite group and ground states given by injective matrix product states, we prove that this tripartite signal reproduces the partition functions of the infrared invertible TQFT on surfaces with flat $G$-bundles, and that finitely many of them fix the phase completely. We conjecture the analogous statement in all dimensions.

\end{abstract}

\maketitle

\section{Introduction}

The ground state of a symmetry-protected topological (SPT) phase \cite{Gu:2009dr,Pollmann:2009mhk,Senthil:2015,Chen:2011pg} poses a puzzle from the point of view of entanglement. Once the symmetry is forgotten, the phase is trivial: the state carries no long-range entanglement, and the partition functions of its infrared (IR) theory on closed manifolds are all equal to one (up to a non-universal Euler counterterm). Yet, as long as the symmetry $G$ is preserved, the state cannot be connected to a product state without closing the gap. What distinguishes SPT phases from one another is their response to a background for the symmetry \cite{Dijkgraaf:1989pz,Chen:2011pg,Levin:2012yb,Kapustin:2015uma}: for a finite group $G$, the partition function $Z(M,f)$ on a closed manifold $M$ with a flat $G$-bundle $f:M\rightarrow BG$ is in general a non-trivial phase. How to recover this information from the groundstate wavefunction?

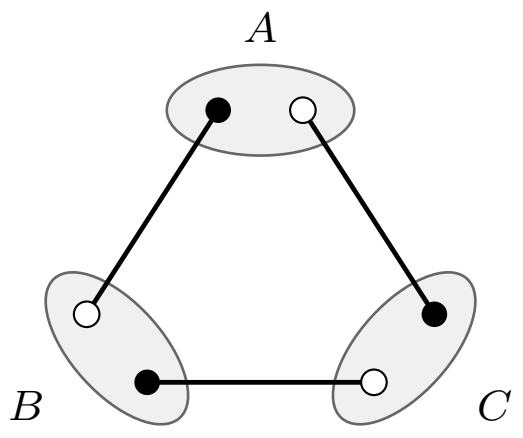
\begin{figure}[t]
\centering
\begin{tikzpicture}[scale=1.0, every node/.style={font=\footnotesize},
  party/.style={draw=black!60, fill=black!6, line width=0.5pt},
  pair/.style={line width=0.9pt},
  endr/.style={circle, fill=black, inner sep=1.7pt},
  endl/.style={circle, draw=black, fill=white, inner sep=1.7pt}]
\draw[party] (0,1.0) ellipse (0.62 and 0.3);
\draw[party, rotate around={-48:(-0.95,-0.575)}] (-0.95,-0.575) ellipse (0.62 and 0.3);
\draw[party, rotate around={48:(0.95,-0.575)}] (0.95,-0.575) ellipse (0.62 and 0.3);
\coordinate (a1) at (-0.28,1.0); \coordinate (a2) at (0.28,1.0);
\coordinate (b1) at (-1.15,-0.35); \coordinate (b2) at (-0.75,-0.8);
\coordinate (c1) at (0.75,-0.8); \coordinate (c2) at (1.15,-0.35);
\draw[pair] (a1) -- (b1); \draw[pair] (b2) -- (c1); \draw[pair] (c2) -- (a2);
\node[endr] at (a1) {}; \node[endl] at (b1) {};
\node[endr] at (b2) {}; \node[endl] at (c1) {};
\node[endr] at (c2) {}; \node[endl] at (a2) {};
\node at (0,1.55) {$A$}; \node at (-1.55,-0.95) {$B$}; \node at (1.55,-0.95) {$C$};
\end{tikzpicture}
\caption{Three parties sharing one Bell pair (solid line) across each interface. The group $G=\DZ_2\times\DZ_2$ acts on the black ends by a projective representation $\rho$ and on the white ends by its conjugate $\bar\rho$, so that each party carries an ordinary representation. The state is a product of bipartite states, but it admits no decomposition into one- and two-party layers that is compatible with the symmetry.}
\label{fig:bell-triangle}
\end{figure}

A simple example can be used towards figuring out the answer. Consider three parties $A$, $B$, $C$ and a state which is a product of Bell pairs, in such a way that the three parties are entangled only via bipartite contributions with each other, as in Figure~\ref{fig:bell-triangle}. As a state, this is not genuinely tripartite entangled: it is a product of three two-party states. Now consider a symmetry $G=\DZ_2\times\DZ_2$, with generators $a$ and $b$, that act on one end of each pair by the Pauli matrices $X$ and $Z$ respectively, and on the other end by their complex conjugates. Each Bell pair is invariant, and each party, which holds two ends, carries an ordinary representation of $G$ (although each end separately carries a projective one, since $X$ and $Z$ anticommute). Splitting the state into its three pairs therefore requires splitting the symmetry action at each party into projective pieces and this cannot be avoided. There is no local change of basis respecting the $G$ symmetry that can bring the state to a product of pieces, each shared by fewer than three parties, with $G$ acting by an ordinary representation on each party's share of each piece. The three Bell pairs therefore carry a form of genuine tripartite entanglement, but only as long as the symmetry is respected.

The main purpose of this paper is to make this notion precise, by constructing computable quantities that detect this \textit{symmetry-protected multipartite entanglement}. We formulate general conjectures about the relation of such quantities with SPTs and we present a through analysis of the 1+1 dimensional case, where we study the relation of MPS with $G$-SPTs in detail and use it to motivate our conjectures.

\medskip

Our example above suggests the following definition. Consider a pure state $|\psi\rangle\in\bigotimes_{a=1}^q\CH_a$ of $q$ parties, together with a unitary representation $u_a$ of $G$ on each $\CH_a$, such that the ray of $|\psi\rangle$ is invariant under $\bigotimes_a u_a(g)$. Ordinary multipartite entanglement is a property of the state up to local unitary transformations. Here we allow only the subgroup $LU_G$ of products $\bigotimes_a V_a$ in which every $V_a$ commutes with $u_a(g)$ for all $g\in G$ (see \cite{Bartlett:2006,Bartlett:2007} for entanglement under symmetry-restricted operations). We call the state \emph{layerwise $G$-separable} if an $LU_G$ transformation takes it to a tensor product of layers, each supported on a proper subset of the parties, such that at every party the symmetry action factors across the layers into ordinary representations of $G$. If no such decomposition exists, the state contains \emph{symmetry-protected genuine $q$-partite entanglement}.

The next step is to construct generalizations of the multi-invariants studied in \cite{DelZotto:2026fpw,DelZotto:2026dkg} that are capable of detecting it. An ordinary multi-invariant contracts $n$ copies of $|\psi\rangle$ with $n$ copies of $\langle\psi|$ according to a bipartite graph $\Gamma$ with edges of $q$ colors: an edge of color $a$ pairs the Hilbert space of party $a$ in a ket replica with its dual in a bra replica. We decorate every edge $e$ of color $a$ with a group element $h_e\in G$ and insert $u_a(h_e)$ in the corresponding contraction. The resulting $G$-refined multi-invariant is denoted by $\CZ(\Gamma,\{h\};|\psi\rangle)$; such quantities were also studied recently in \cite{Sohal:2026tpv}, under the name of symmetry-twisted multi-entropies, in the context of 2+1d SPT phases. We restrict to decorations chosen so that a layer shared by fewer than $q$ parties never sees more than a gauge transformation; the precise conditions are given in Section \ref{sec:signals} (admissible decorations). The quantity of interest is the ratio
\begin{equation}
\CR(\Gamma,\{h\};|\psi\rangle)
=
\frac{\CZ(\Gamma,\{h\};|\psi\rangle)}
     {\CZ(\Gamma,\{1\};|\psi\rangle)}
\label{eq:intro-signal}
\end{equation}
of the multi-invariant with and without the symmetry insertions. We prove (Theorem \ref{thm:cancellation}) that, for any $q\geq3$, $\CR$ is invariant under $LU_G$, multiplicative under stacking of layers, and equal to one on every layerwise $G$-separable state. It is therefore a \textit{signal of symmetry-protected genuine $q$-partite entanglement}. For the three Bell pairs of Figure~\ref{fig:bell-triangle}, the three-replica graph that encodes a torus, decorated by the holonomies $a$ and $b$ along its two cycles, gives $\CR=\frac12\mathrm{Tr}(XZXZ)=-1$ (which we show in detail in Section \ref{sec:signals}).

Let us point out that the value $-1$ is not an accident: it is the torus partition function of the $\DZ_2\times\DZ_2$ SPT phase for this ground state. Bosonic 1+1d $G$-SPT phases are classified by \footnote{Throughout the paper we work with the simplicial/singular (co)homology theory of the classifying space $BG$, which is isomorphic to the algebraically defined group (co)homology of $G$.} $[\omega]\in H^2(BG,U(1))$ \cite{Chen:2011pg,chen2011classification,schuch2011classifying}, their ground states are injective matrix product states (MPS) \cite{fannes1992finitely,perez2007matrix,perez2008string,pollmann2010entanglement}, and the IR TQFT has partition function $Z_{G,[\omega]}(\Sigma,f)=\langle f^*\omega,[\Sigma]\rangle$ on a closed oriented surface $\Sigma$ with a flat $G$-bundle $f$ \cite{Dijkgraaf:1989pz,turaev1999homotopyfieldtheorydimension,Kapustin:2015uma,Shiozaki:2016cim,kapustin2017topological}. We divide the chain into three intervals. A graph $\Gamma$ with three colors then encodes a triangulated surface $\Sigma_\Gamma$, and a flat $G$-bundle $f$ on $\Sigma_\Gamma$ gives such a decoration $\{h\}$ of $\Gamma$. We prove that, for an injective MPS, the $G$-refined multi-invariant is the product of $Z_{G,[\omega]}(\Sigma_\Gamma,f)$ and a non-universal factor, which is a product of moments of the bipartite entanglement spectrum, one for each vertex of the triangulation, and does not depend on the bundle; see (\ref{eq:main-result}). The non-universal factor therefore cancels in the signal, and
\begin{equation}
\lim_{\text{size} \to \infty}\,\frac{\CZ(\Gamma,\{h\};|\psi\rangle)}{\CZ(\Gamma,\{1\};|\psi\rangle)}=Z_{G,[\omega]}(\Sigma_\Gamma,f),
\label{eq:intro-ratio}
\end{equation}
with corrections exponentially small in the sizes of the intervals, and with exact equality, for intervals of any size, for the fixed-point state.

Moreover, for any finite group $G$, finitely many of these signals determine the phase. Using Hopf's formula \cite{brown2012cohomology,PutmanHopfGeometry} we identify a finite set of closed surfaces with flat $G$-bundles, one for each element of a generating set of $H_2(BG,\DZ)$, whose partition functions fix $[\omega]$. Such a finite set is expected to exist for any semisimple TQFT \cite{johnson2022classification}, but is not presently known even in 2+1d. For abelian $G$ tori suffice \cite{Shiozaki:2016cim}. In general they do not \cite{Kobayashi:2025ykb}: there is a group of order 64 \cite{moravec2012unramified,davydov2014bogomolov,Kobayashi:2025pxs} with a non-trivial SPT phase whose partition function is trivial on every torus, and which we detect on a surface of genus two. On the entanglement side, for every genus $g$ we give a three-colored graph $\Gamma_g$ with $2g+1$ replicas, the smallest number possible for three parties \cite{lins1995gems}, and show that the symmetry can always be taken to act on a single party. A finite collection of tripartite signals, each using $2g_i+1$ copies of the ground state, thus determines the IR TQFT completely from the microscopic wavefunction.

\medskip

Nothing in our construction is special to three parties, and we conjecture that the same relation holds in any dimension. For a gapped $G$-symmetric system in $d$ spacetime dimensions, with space divided into $d+1$ large regions, the signal associated with a closed $d$-manifold $M$ and a flat $G$-bundle $f$ on it computes the response of the IR TQFT to the background, $Z(M,f)/Z(M,0)$; for an SPT phase this is the partition function itself. The physical picture is simple. The regions are arranged so that no point of space belongs to all of them. Short-range entanglement is then always shared by fewer than $d+1$ parties, and the signal is blind to it; what survives is topological. The precise statements, which refine the Topological Signal and Effective Layer Decomposition conjectures of \cite{DelZotto:2026dkg}, are given in Section \ref{sec:response-conjecture}. The 1+1d result above establishes them for injective MPS.

\medskip

Finally let us comment about our motivation for this study, which comes from the general problem of extracting the IR quantum field theory from a microscopic lattice state. Unitary QFTs are determined by their partition functions on closed manifolds \cite{McNamara:2026isz}, a result which builds on the universal construction of \cite{blanchet1995topological} (see also \cite{freedman2005universal,Calegari:2008cw,khovanov2020universal}). One would therefore like to know which lattice observables compute these partition functions. For gapped systems much of the IR data can be read off from the ground-state wavefunction \cite{Kitaev:2005dm,Levin_2006,Li_2008,Haegeman:2012pex,pollmann2012detection,Zeng:2015pxf,Haah:2014iuw,Shiozaki:2016cim,Kawagoe_2020,Shi:2019mlt,Cian:2022vjb,Jiang_2012,Zhang:2011jd,Liu:2023fuc,Sheffer:2025jtc,Sheffer:2025zyr}. In \cite{DelZotto:2026fpw} it was proposed, and verified for the Levin-Wen models in 2+1d, that the partition functions of the IR TQFT are encoded in the genuine multipartite entanglement of the ground state, through the multi-invariants of graphs encoding closed manifolds. In \cite{DelZotto:2026dkg} the proposal was verified for the Chen-Hsin state in 4+1d, and it was shown that which partition functions can be separated from the non-universal factors is governed by bordism. For SPT phases this reconstruction is ineffective, precisely because all the partition functions without background are trivial. The present paper supplies the missing ingredient: the background enters through symmetry insertions on the edges of the graph, and what the resulting signal measures is entanglement that is genuinely multipartite only in the presence of the symmetry.

\medskip
The paper is organized as follows. Sections \ref{sec:1+1d SPTs and TQFTs}--\ref{sec:mps-multi-invariants} are devoted to the 1+1-dimensional case. In Section \ref{sec:1+1d SPTs and TQFTs} we review 1+1d $G$-SPT phases, their MPS description and their continuum TQFT counterparts. In Section \ref{sec:partition functions from Hopf} we use Hopf's formula to identify the surfaces with $G$-bundles whose partition functions determine the SPT phase completely. In Section \ref{sec:multi-invariants-and-2-manifolds} we define the $G$-refined tripartite multi-invariants, and in Section \ref{sec:mps-multi-invariants} we evaluate them on the ground state, proving our main result for 1+1d SPT phases. In Section \ref{sec:signals} we introduce the signal of symmetry-protected entanglement for any number of parties and formulate the symmetry-refined Topological Signal and Effective Layer Decomposition conjectures. Examples are worked out in Section \ref{sec:examples}, and we present our conclusions in Section \ref{sec:conclusion}.
\section{A lightning review: 1+1d SPTs, MPS, Dijkgraaf-Witten, and all that}

\label{sec:1+1d SPTs and TQFTs}

A 1+1d bosonic symmetry-protected topological (SPT) phase is a short-range entangled phase protected by a symmetry $G$. Such phases are classified by a cohomology class $[\omega] \in H^2(BG,U(1))$ \cite{Gu:2009dr, Pollmann:2009mhk,Chen:2011pg}. In this section, we will review the description of the ground states of 1+1d $G$-SPTs as matrix product states (MPS) \cite{fannes1992finitely,perez2007matrix,hastings2007area}. We will also review $G$-equivariant invertible TQFTs which describe the infrared physics of $G$-SPTs \cite{turaev1999homotopyfieldtheorydimension,Kapustin:2015uma,Shiozaki:2016cim}. 

Consider the ground state $|\psi\rangle$ of a gapped $G$-symmetric Hamiltonian on a periodic chain of $L$ sites, with the symmetry acting on-site,
\begin{equation}
U(h)=\bigotimes_{j=1}^{L}u_j(h),\qquad h\in G,
\label{eq:onsite-action-mps}
\end{equation}
where $u(h)$ is a unitary representation of $G$ on the local Hilbert space. Such a state can be represented as an MPS \cite{fannes1992finitely,perez2007matrix,hastings2007area}
\begin{equation}
|\psi\rangle=\sum_{m_1,\ldots,m_L}\mathrm{Tr}\left(A^{m_1}A^{m_2}\cdots A^{m_L}\right)|m_1m_2\ldots m_L\rangle,
\label{eq:mps}
\end{equation}
where $A^{m}$ are $D\times D$ matrices acting on the virtual (bond) space $V\cong \mathbb{C}^D$ \footnote{For simplicity we assume translation invariance. All the statements below hold for site-dependent matrices $A^m_j$ as well, with obvious modifications.}. 

Below we use the standard graphical notation for tensor networks, with the following conventions. A $D\times D$ matrix $X$ is represented by a node on an oriented line, with the incoming end of the line carrying the first index and the outgoing end carrying the second one. The tensor $A^m$ is represented by a node on the bond line with an additional physical leg, oriented towards the node. Complex conjugation reverses the orientation of all the lines of a diagram:
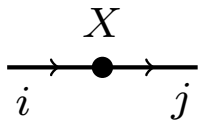
\begin{eqnarray}
&&
\begin{tikzpicture}[mpsdiag]
\draw[bond] (-0.9,0) -- (0,0); \draw[bond] (0,0) -- (0.9,0);
\node[tens,label={above:$X$}] at (0,0) {};
\node at (-0.75,-0.32) {$i$}; \node at (0.75,-0.32) {$j$};
\end{tikzpicture}
=X_{ij}\,,\quad
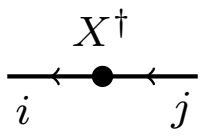
\begin{tikzpicture}[mpsdiag]
\draw[bond] (0,0) -- (-0.9,0); \draw[bond] (0.9,0) -- (0,0);
\node[tens,label={above:$X^\dagger$}] at (0,0) {};
\node at (-0.75,-0.32) {$i$}; \node at (0.75,-0.32) {$j$};
\end{tikzpicture}
=\bar{X}_{ij}=(X^{\dagger})_{ji}\,,
\nonumber \\
&&
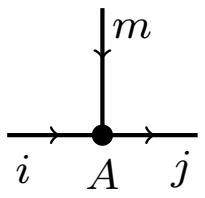
\begin{tikzpicture}[mpsdiag]
\draw[bond] (-0.9,0) -- (0,0); \draw[bond] (0,0) -- (0.9,0);
\draw[bond at=0.4] (0,1.2) -- (0,0);
\node[tens,label={[label distance=-1pt]below:$A$}] at (0,0) {};
\node at (0.28,1.0) {$m$};
\node at (-0.75,-0.32) {$i$}; \node at (0.75,-0.32) {$j$};
\end{tikzpicture}
=A^m_{ij}\,,\quad
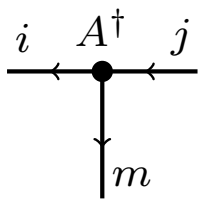
\begin{tikzpicture}[mpsdiag]
\draw[bond] (0,0) -- (-0.9,0); \draw[bond] (0.9,0) -- (0,0);
\draw[bond at=0.6] (0,0) -- (0,-1.2);
\node[tens,label={[label distance=-1pt]above:$A^\dagger$}] at (0,0) {};
\node at (0.28,-1.0) {$m$};
\node at (-0.75,0.32) {$i$}; \node at (0.75,0.32) {$j$};
\end{tikzpicture}
=\bar{A}^m_{ij}=(A^{m\dagger})_{ji}\,.
\label{eq:graphical-conventions}
\end{eqnarray}
Joining the ends of two lines contracts the corresponding indices. In particular, a sequence of nodes along a line represents the product of the corresponding matrices, taken in the order of the orientation, and a closed line represents the trace. The MPS (\ref{eq:mps}) is thus a closed oriented line with $L$ nodes $A$ and $L$ free physical legs, see Figure \ref{fig:segment-symmetry}, and the conjugate state $\langle\psi|$ is the same line with the opposite orientation and the nodes $A^\dagger$.

The state is short-range entangled if the MPS is \textit{injective}, that is, if the transfer matrix
\begin{equation}
E=\sum_m A^m\otimes \bar{A}^m
\label{eq:transfer-matrix}
\end{equation}
has a unique eigenvalue $\lambda$ of the largest absolute value \cite{perez2007matrix}. We denote the corresponding left and right eigenvectors by $\ell$ and $r$. They can be understood as $D\times D$ matrices, which can be chosen to be positive definite, satisfying 
\begin{equation}
\sum_m A^{m\dagger}\,\ell\, A^m=\lambda\,\ell,\quad \sum_m A^{m}\,r\, A^{m\dagger}=\lambda\, r,\quad \mathrm{Tr}(\ell r)=1.
\label{eq:fixed-points}
\end{equation}
Graphically, the two eigenvalue equations read
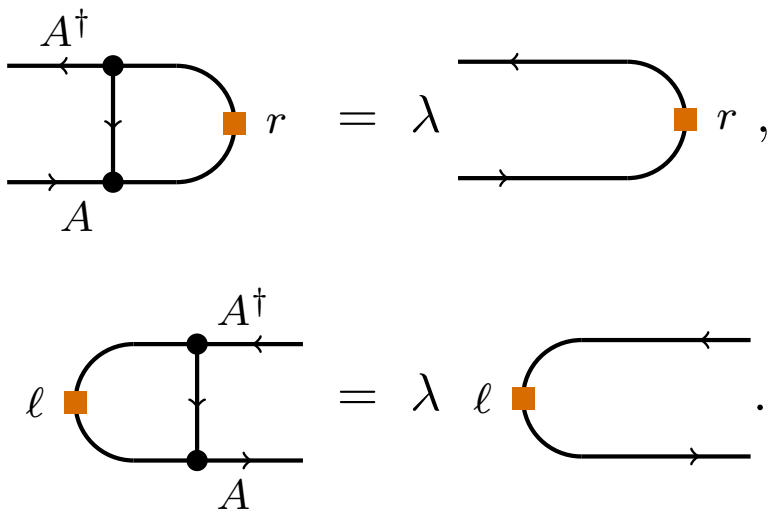
\begin{eqnarray}
\begin{tikzpicture}[mpsdiag]
\mpscap{r}\mpsrung{left}
\end{tikzpicture}
&=&\lambda\;
\begin{tikzpicture}[mpsdiag]
\mpscap{r}
\end{tikzpicture},
\nonumber \\
\begin{tikzpicture}[mpsdiag]
\mpscup{\ell}\mpsrung{right}
\end{tikzpicture}
&=&\lambda\;
\begin{tikzpicture}[mpsdiag]
\mpscup{\ell}
\end{tikzpicture}.
\label{eq:fixed-points-graphical}
\end{eqnarray}
Here the lower line is the bond of a ket replica, the upper line is the bond of a bra replica, and the vertical line is the contracted physical index. We refer to the lines joining the bonds of the two replicas through the nodes $r$ and $\ell$ as the cap and the cup, respectively. For a large number $N$ of sites the transfer matrix is dominated by its largest eigenvalue:
\begin{equation}
E^N=\lambda^N\,|r)(\ell|\,\left(1+O(e^{-N/\xi})\right),
\label{eq:transfer-matrix-limit}
\end{equation}
where $\xi$ is the correlation length, determined by the ratio of the two largest eigenvalues of $E$. Graphically, (\ref{eq:transfer-matrix-limit}) means that the ladder formed by a segment of $N$ sites of a ket replica and of a bra replica, with the physical indices contracted, is replaced by the cap $r$ and the cup $\ell$ closing the bonds of the two replicas at the two ends of the segment:
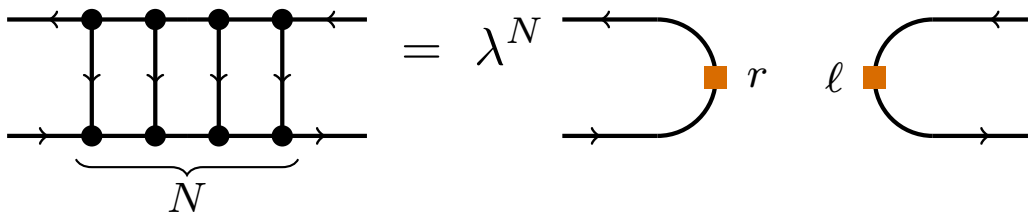
\begin{eqnarray}
\begin{tikzpicture}[mpsdiag, baseline={([yshift=-0.5ex]0,0.55)}]
\draw[bond at=0.23] (-0.8,0) -- (0.9,0); \draw[bond at=0.77] (0.9,0) -- (2.6,0);
\draw[bond at=0.23] (2.6,1.1) -- (0.9,1.1); \draw[bond at=0.77] (0.9,1.1) -- (-0.8,1.1);
\foreach \x in {0,0.6,1.2,1.8} {\draw[bond] (\x,1.1) -- (\x,0); \node[tens] at (\x,0) {}; \node[tens] at (\x,1.1) {};}
\draw[decorate,decoration={brace,mirror,amplitude=3pt}] (-0.15,-0.22) -- (1.95,-0.22) node[midway,below=1pt] {$N$};
\end{tikzpicture}
&=&\lambda^N\;
\begin{tikzpicture}[mpsdiag, baseline={([yshift=-0.5ex]0,0.55)}]
\draw[bond at=0.4] (-0.9,0) -- (0,0); \draw[bare] (0,0) arc (-90:90:0.55); \draw[bond at=0.6] (0,1.1) -- (-0.9,1.1); \node[fp,label={right:$r$}] at (0.55,0.55) {};
\draw[bond at=0.4] (3.5,1.1) -- (2.6,1.1); \draw[bare] (2.6,1.1) arc (90:270:0.55); \draw[bond at=0.6] (2.6,0) -- (3.5,0); \node[fp,label={left:$\ell$}] at (2.05,0.55) {};
\end{tikzpicture}
\nonumber \\
&&\times\left(1+O(e^{-N/\xi})\right).
\label{eq:transfer-matrix-limit-graphical}
\end{eqnarray}

The invariance of the state under the symmetry implies that \cite{perez2008string,pollmann2010entanglement,chen2011classification,schuch2011classifying}
\begin{equation}
\sum_{m'}u(h)_{mm'}\,A^{m'}=\alpha(h)\,\rho(h)^{-1}\,A^{m}\,\rho(h),
\label{eq:mps-symmetry}
\end{equation}
where $\alpha:G\rightarrow U(1)$ is a one-dimensional representation and $\rho$ is a projective representation of $G$ on the bond space $V$, which can be chosen to be unitary:
\begin{equation}
\rho(g)\rho(h)=\omega(g,h)\,\rho(gh),\qquad \omega\in Z^2(G,U(1)).
\label{eq:projective-rep}
\end{equation}
The class $[\omega]\in H^2(BG,U(1))$ is the invariant of the SPT phase, while $\alpha$ is the charge of a single site, so that $U(h)|\psi\rangle=\alpha(h)^{L}|\psi\rangle$. We do not assume that $\alpha$ is trivial. As we discuss in Section \ref{sec:replica-network}, its contribution to the multi-invariant can be removed by  a choice of gauge for the symmetry insertions. We take the cocycle $\omega$ to be normalized, $\omega(1,h)=\omega(h,1)=1$, that is, $\rho(1)=\mathds{1}$. No further conditions on the phases of $\rho(h)$ will be needed. Graphically, (\ref{eq:mps-symmetry}) and its complex conjugate read
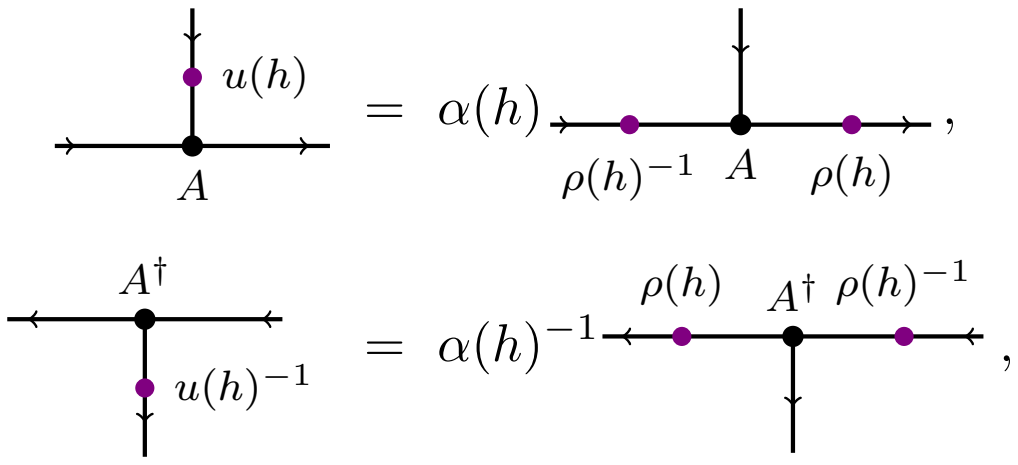
\begin{eqnarray}
\begin{tikzpicture}[mpsdiag]
\draw[bond at=0.15] (-1.3,0) -- (0,0); \draw[bond at=0.85] (0,0) -- (1.3,0);
\draw[bond at=0.25] (0,1.3) -- (0,0);
\node[tens,label={[label distance=-1pt]below:$A$}] at (0,0) {};
\node[ins,label={right:$u(h)$}] at (0,0.65) {};
\end{tikzpicture}
&=&\alpha(h)
\begin{tikzpicture}[mpsdiag]
\draw[bond at=0.1] (-1.8,0) -- (0,0); \draw[bond at=0.9] (0,0) -- (1.8,0);
\draw[bond at=0.4] (0,1.1) -- (0,0);
\node[tens,label={[label distance=-1pt]below:$A$}] at (0,0) {};
\node[ins,label={below:$\rho(h)^{-1}$}] at (-1.05,0) {};
\node[ins,label={below:$\rho(h)$}] at (1.05,0) {};
\end{tikzpicture}\,,
\nonumber \\
\begin{tikzpicture}[mpsdiag]
\draw[bond at=0.85] (0,0) -- (-1.3,0); \draw[bond at=0.15] (1.3,0) -- (0,0);
\draw[bond at=0.75] (0,0) -- (0,-1.3);
\node[tens,label={[label distance=-1pt]above:$A^\dagger$}] at (0,0) {};
\node[ins,label={right:$u(h)^{-1}$}] at (0,-0.65) {};
\end{tikzpicture}
&=&\alpha(h)^{-1}
\begin{tikzpicture}[mpsdiag]
\draw[bond at=0.9] (0,0) -- (-1.8,0); \draw[bond at=0.1] (1.8,0) -- (0,0);
\draw[bond at=0.6] (0,0) -- (0,-1.1);
\node[tens,label={[label distance=-1pt]above:$A^\dagger$}] at (0,0) {};
\node[ins,label={above:$\rho(h)$}] at (-1.05,0) {};
\node[ins,label={above:$\rho(h)^{-1}$}] at (1.05,0) {};
\end{tikzpicture}\,,
\label{eq:mps-symmetry-graphical}
\end{eqnarray}
where the unitarity of $u(h)$ and $\rho(h)$ was used in the second line. In both cases the operator on the physical leg is traded for the insertion of $\rho(h)^{-1}$ on the bond along which the line enters the node and of $\rho(h)$ on the bond along which it leaves it.
In the low-energy limit, a 1+1d SPT is described by the ungauged Dijkgraaf-Witten theory $\CT_{G,\omega}$ \cite{Dijkgraaf:1989pz,turaev1999homotopyfieldtheorydimension,Kapustin:2015uma,Shiozaki:2016cim}. For our purposes, this TQFT can be understood as a machine that computes a number called the partition function on an input 2-manifold with a $G$-bundle.  More explicitly, consider a closed two-dimensional manifold. Since these are classified by the genus $g$, we will denote this manifold as $\Sigma_g$. A $G$-bundle on $\Sigma_g$ is specified by a map $f:\Sigma_g \to BG$ where $BG$  is the classifying space of $G$. The partition function of $\CT_{G,\omega}$ is given by 
\be
\label{eq:SPT partition function}
Z_{G,[\omega]}(\Sigma_g,f)= \langle f^{*}\omega, [\Sigma_g] \rangle~,
\ee
where $f^{*}\omega$ is the pull-back of the 2-cocycle from $BG$ to $\Sigma_g$ and $\langle f^{*}\omega, [\Sigma_g] \rangle$ is the evaluation of $f^{*}\omega$ on the fundamental class $[\Sigma_g]$ of $\Sigma_g$. The partition function $Z_{G,[\omega]}$ can be explicitly computed by choosing a triangulation $K$ with a branching structure for the manifold $\Sigma_g$ \cite[Appendix E]{Chen:2011pg}.  A
branching structure is an orientation of every edge of $K$ such that no
triangle contains an oriented cycle.  A flat $G$-bundle $f:\Sigma_g \to BG$ is described by assigning group elements
\begin{equation}
h_{ij}\in G
\label{eq:state-sum-edge-label}
\end{equation}
to oriented edges $i\to j$, subject to
\begin{equation}
h_{ji}=h_{ij}^{-1},
\qquad
h_{ij}h_{jk}=h_{ik}
\label{eq:state-sum-flatness}
\end{equation}
on every branched triangle $i\to j\to k$.  The second equation is the lattice
flatness condition.  A gauge transformation is specified by a choice of group elements $g_i \in G$ for each vertex and acts as
\be
h_{ij} \to g_i h_{ij} g_j^{-1}~.
\ee
Given a normalized two-cocycle $\omega$, the
fixed-background SPT state sum is
\begin{equation}
\label{eq:SPT partition function explicit}
Z_{G,[\omega]}(\Sigma_g,f)
=
\prod_{\Delta=[ijk]\in K_2}
\omega(h_{ij},h_{jk})^{\epsilon(\Delta)}.
\end{equation}
Here $\epsilon(\Delta)=\pm 1$ depending on the chirality of the triangle induced by the branching, with $\epsilon(\Delta)=+1$ for $i\to j\to k$ branching agreeing with the counterclockwise direction.
 
\section{Hopf's formula and partition functions to distinguish 1+1d SPTs}

\label{sec:partition functions from Hopf}

In this section, we will show that the 1+1d invertible TQFT $\CT_{G,\omega}$ is determined by its partition function on a set of closed 2-manifolds $\Sigma_{g_1},\dots,\Sigma_{g_n}$, where $g_i$ are the genera of the manifolds. To this end, we begin by noting that for a finite group $G$, we have the isomorphism
\be
H^2(BG,U(1)) \cong \text{Hom}(H_2(BG,\mathds{Z}),U(1)).
\ee
In other words, a cohomology class in $H^2(BG,U(1))$ is determined by a character of the group $H_2(BG,\mathds{Z})$. The homology group $H_2(BG,\mathds{Z})$ has an explicit description given by Hopf's formula \cite[Chapter II.5.]{brown2012cohomology}. To describe this, let
\begin{equation}
G=F/R
\label{eq:presentation}
\end{equation}
be a finite presentation, where $F$ is a free group and $R$ is the normal
subgroup of relators.  More explicitly, if
\begin{equation}
F=\langle z_1,\ldots,z_m\rangle ,
\label{eq:free-group-generators}
\end{equation}
then $R\subset F$ is the normal subgroup generated by the words that are
declared to be trivial in $G$, and the quotient map
\begin{equation}
\pi:F\longrightarrow G
\label{eq:free-to-g-quotient-map}
\end{equation}
sends a word in the $z_i$ to the corresponding element of $G$.

Hopf's formula gives a purely presentation-theoretic description of the
Schur multiplier:
\begin{equation}
H_2(BG,\DZ)
\cong
\frac{R\cap [F,F]}{[F,R]} .
\label{eq:hopf-formula}
\end{equation}
Here $[F,F]$ is the commutator subgroup of $F$, and $[F,R]$ is the
subgroup generated by commutators
\begin{equation}
[f,r]
=
frf^{-1}r^{-1},
\qquad
f\in F,\quad r\in R.
\label{eq:fr-commutators}
\end{equation}

Let $x \in H_2(BG,\DZ)$. By \eqref{eq:hopf-formula}, it can be written as some element in $R\cap [F,F]$. Therefore, we have 
\begin{equation}
x
=
\prod_{\ell=1}^{g_x}[u_{\ell},v_{\ell}]
\qquad
u_{\ell},v_{\ell}\in F.
\label{eq: x as a product} 
\ee
Since $x$ is also an element in $R$, under the projection $\pi: F\to G$, we have 
\be
\prod_{\ell=1}^{g_x}[\pi(u_{\ell}),\pi(v_{\ell})]=1
\label{eq: applying projection to x}
\ee
Following \cite{PutmanHopfGeometry} (see also \cite{Dierigl:2026psj}), consider a closed 2-manifold $\Sigma_{g_x}$ specified by the genus $g_x$.  A $G$-bundle on $\Sigma_{g_x}$ is specified by a map $f:\Sigma_{g_x}\to BG$ which in turn is determined by a map from the fundamental group $\pi_1(\Sigma_{g_x})$ to $G$. For a genus $g_x$ Riemann surface without punctures
\begin{equation}
\pi_1(\Sigma_{g_x})
=
\left\langle
A_1,B_1,\ldots,A_{g_x},B_{g_x}
\ \middle|\
\prod_{i=1}^{g_x} [A_i,B_i]=1
\right\rangle .
\label{eq:surface-pi1-overview}
\end{equation}
Therefore, a flat $G$-bundle is represented by a tuple
\begin{equation}
(a_1,b_1,\ldots,a_{g_x},b_{g_x})\in G^{2g_x}
\quad \text{such that} \quad
\prod_{i=1}^{g_x} [a_i,b_i]=1 .
\label{eq:g-bundle-tuple-overview}
\end{equation}
Two such tuples determine isomorphic bundles exactly when they are related by
simultaneous conjugation by an element of $G$:
\begin{equation}
(a_i,b_i)_{i=1}^{g_x}
\sim
(h a_i h^{-1},h b_i h^{-1})_{i=1}^{g_x} .
\label{eq:simultaneous-conjugation}
\end{equation}
Using \eqref{eq: x as a product} and \eqref{eq: applying projection to x}, we find that $x$ specifies a map $f_{x}: \Sigma_{g_x}\to BG$, and therefore a $G$-bundle on $\Sigma_{g_x}$. Its push-forward,
\begin{equation}
f_{x*}:H_2(\Sigma_{g_x},\DZ)\longrightarrow H_2(BG,\DZ),
\label{eq:induced-homology-map}
\end{equation}
is given by
\cite{PutmanHopfGeometry}
\begin{equation}
f_{x*}([\Sigma_{g_x}])=x.
\end{equation}
Choosing $x$ to be a set of generators $x_1\dots x_n$ of $H_2(BG,\mathds{Z})$, $g_i=g_{x_i}$, $f_i=f_{x_i}$, we find that $f_{i*}([\Sigma_{g_i}])=x_i$ for all $i=1,\dots n$. 

Moreover, the partition function \eqref{eq:SPT partition function} can be written as
\be
Z_{G,[\omega]}(\Sigma_g,f)= \langle \omega , f_{*} [\Sigma_g]\rangle~.
\ee
This shows that the partition function $Z_{G,[\omega]}$ is the evaluation of the 2-cocycle $\omega$, which is a character of the group $H_2(BG,\mathds{Z})$ on $f_{*} [\Sigma_g]$. Since $[\omega]$ is a character of this group, it is completely determined by its evaluation on the generators $x_1,\dots, x_n$.
Therefore, the set of partition functions 
\be
Z_{G,[\omega]}(\Sigma_{g_1},f_1)~,~\dots~,~Z_{G,[\omega]}(\Sigma_{g_n},f_n)
\ee
determines $[\omega]$ on all generators of $H_2(BG,\mathds{Z})$, and hence completely determines the cohomology class $[\omega]\in H^2(BG,U(1))$. 

\subsection{Example: Abelian $G$}

Let $G$ be an abelian group which can be written in the form
\begin{equation}
G
=
\prod_{i=1}^m \DZ_{N_i}
\label{eq:finite-abelian-group-section-five}
\end{equation}
with generators $e_i$.  Use the presentation
\begin{equation}
G
=
\left\langle
z_1,\ldots,z_m
\ \middle|\
z_i^{N_i}=1,\ [z_i,z_j]=1\text{ for }1\leq i<j\leq m
\right\rangle .
\label{eq:finite-abelian-presentation-section-five}
\end{equation}
Thus $G=F/R$, where $F=\langle z_1,\ldots,z_m\rangle$ is free and $R$
is normally generated by $z_i^{N_i}$ and $[z_i,z_j]$. Note that, by definition $[F,F]$ is the kernel of the abelianization map
\be
[F,F]=\text{ker}(F\to F_{\text{ab}}=F/[F,F]\cong \DZ^m)~.
\ee
Therefore, for an element $z_{i_1}^{n_{1}}\dots z_{i_m}^{n_m}$ to be in $[F,F]$, we must have $\sum_{j:\,i_j=k} n_j =0,\;\forall k$. It follows that the generators $z_i^{N_i}$ in $R$ are not in $[F,F]$. Taking into account that $R/[F,R]\subset F/[F,R]$ is central, this shows that $(R\cap [F,F])/[F,R]$ is generated by single commutators of the form
\begin{equation}
[z_i,z_j] ~,~1\leq i<j\leq m.
\ee
Therefore, using Hopf's formula \eqref{eq:hopf-formula}, generators of $H_2(BG,\DZ)$ can all be written as single commutators. Hence $g_i=1$ for all $x_i$ and the resulting Riemann surfaces are always tori $\Sigma_{g_i} = \mathbb T^2$ for all $i$. This recovers the well-known fact that 1+1d SPTs protected by abelian groups can be distinguished by the partition function of the continuum invertible TQFT on the torus \cite{Shiozaki:2016cim}. 

\subsection{Example: Moravec Group}
\label{sec: Moravec}
Consider the group $G=F/R$, where $F$ is the free group with six generators $g_1,\dots,g_6$ and $R$ is normally generated by the relators
\bea
&& g_1^2~,~ g_2^{-1}g_1^{-1}g_2g_1g_4^{-1}~,~ g_3^{-1}g_1^{-1}g_3g_1g_5^{-1}~,~ 
  g_4^{-1}g_1^{-1}g_4g_1g_6^{-1}~,~ \nonumber \\ 
  && g_5^{-1}g_1^{-1}g_5g_1~,~ g_6^{-1}g_1^{-1}g_6g_1~,~ g_2^2g_4^{-1}~,~ g_3^{-1}g_2^{-1}g_3g_2g_6^{-1}~,~\nonumber \\
  && g_4^{-1}g_2^{-1}g_4g_2~,~ g_5^{-1}g_2^{-1}g_5g_2~,~ 
  g_6^{-1}g_2^{-1}g_6g_2~,~ g_3^2~,~ g_4^{-1}g_3^{-1}g_4g_3~,~\nonumber \\
  &&  g_5^{-1}g_3^{-1}g_5g_3~,~ 
  g_6^{-1}g_3^{-1}g_6g_3~,~ g_4^2g_6^{-1}~,~ g_5^{-1}g_4^{-1}g_5g_4~,~\nonumber \\
  &&  g_6^{-1}g_4^{-1}g_6g_4~,~ g_5^2~,~ 
  g_6^{-1}g_5^{-1}g_6g_5~,~ g_6^2~.
\eea
We can compute the second homology group for this group using GAP to get \footnote{$G$ is the group SmallGroup(64,149) in GAP.}
\be
H_2(BG,\DZ)\cong \DZ_2 \times \DZ_2~.
\ee
The group $G$ was considered by Moravec \cite{moravec2012unramified} (see also \cite{davydov2014bogomolov,Kobayashi:2025pxs,Kobayashi:2025ykb}), who showed that there is a generator of $H_2(BG,\DZ)$ which is not in the subgroup generated by the classes induced from abelian subgroups of $G$. Let us denote this generator by $\gamma$ and the other, which is induced from an abelian subgroup, by $\tau$. There exists a non-zero cohomology class $[\omega]\in H^2(BG,U(1))$ which vanishes on $\tau$. This implies that the corresponding SPT has a trivial torus partition function and therefore cannot be distinguished from the trivial SPT. In fact, in Appendix \ref{ap:Moravec} we use Hopf's formula to argue that the generators $\tau$ and $\gamma$ can be represented as the commutators
\be
\tau= [g_1,g_5] ~,~ \gamma=[g_3,g_2][g_4,g_1]~.
\ee
This shows that all SPTs for the Moravec group can be distinguished using the partition functions on genus one and genus two 2-manifolds. 

\section{A complete invariant for 1+1d SPTs}

For an SPT protected by a group $G$, we have identified a set of partition functions which can determine the cohomology class of the SPT in $H^2(BG,U(1))$. In general, these will be partition functions on manifolds of high genus. Indeed, for any genus $g$, there is an SPT such that it can be distinguished from the trivial SPT only on 2-manifolds of genus $\geq g$ \cite{Kobayashi:2025ykb}. It is desirable to find a way to extract these partition functions directly from the ground state of the $G$-SPT. For this reason in this section we will introduce a notion of \textit{$G$-refined multi-invariants} and show that the latter indeed determine the partition function $Z_{G,[\omega]}(\Sigma_g,f)$ of a $G$-SPT on any given 2-manifold. Our construction then, for each given finite $G$, provides a finite number of multi-invariants that determine the set of partition functions on the 2-manifolds $\Sigma_{g_1},\dots,\Sigma_{g_n}$, and therefore determines the SPT completely by our result of Section \ref{sec:partition functions from Hopf}.

\subsection{Entanglement multi-invariants and 2-manifolds}
\label{sec:multi-invariants-and-2-manifolds}

Let us begin by reviewing the construction of \cite{DelZotto:2026fpw} providing a relation between genuine multipartite
entanglement signals and TQFT partition functions.  A $q$-partite
multi-invariant with replica number $n$ is specified by $q$ permutations
$\sigma_1,\ldots,\sigma_q\in S_n$, and can be written schematically as
\begin{equation}
\CZ(\sigma_1,\ldots,\sigma_q;|\psi\rangle)
=
\langle \psi|^{\otimes n}
(\sigma_1\otimes\cdots\otimes\sigma_q)
|\psi\rangle^{\otimes n}.
\label{eq:multi-invariant}
\end{equation}
The permutations encode which ket-replica index of each party is contracted
with which bra-replica index.  This data is equivalently a bipartite,
$q$-regular, edge-colored graph $\Gamma$:
\begin{equation}
\text{black vertices}
\leftrightarrow
\psi\text{ replicas},
\quad
\text{white vertices}
\leftrightarrow
\overline{\psi}\text{ replicas},
\label{eq:black-white-replicas}
\end{equation}
with a color-$c$ edge from black vertex $a$ to white vertex
$\sigma_c(a)$.  Relabeling black or white replicas changes
$(\sigma_1,\ldots,\sigma_q)$ by a common left or right action of $S_n$,
but leaves the multi-invariant unchanged:
\begin{eqnarray}
\CZ(\sigma_1,\ldots,\sigma_q;\cdot)
&=&
\CZ(\gamma\sigma_1,\ldots,\gamma\sigma_q;\cdot)\nonumber\\
&=&
\CZ(\sigma_1\eta,\ldots,\sigma_q\eta;\cdot).
\label{eq:permutation-gauge-freedom}
\end{eqnarray}

For $2$-manifolds one sets $q=3$.  Each graph vertex is interpreted as an
oriented triangle.  Black and white vertices are triangles of opposite
orientation.  The three edge colors label the three sides of a triangle.
A graph edge of color $c$ glues the color-$c$ side of a black triangle to
the color-$c$ side of a white triangle.  The bipartite condition guarantees
that orientations match across glued edges.

For $q=3$, every connected $3$-regular bipartite edge-colored graph of
this form gives a closed oriented surface. Its genus is determined as follows. Let the graph have $n$ black and $n$ white vertices.  The surface has $F=2n$ faces and $E=\frac{3(2n)}{2}=3n$ edges.  Its vertices are the connected components of the two-colored
subgraphs.  If $b_{ij}$ is the number of connected components of the subgraph with colour $i,j$, then the number of vertices is  $V=b_{12}+b_{13}+b_{23}$.
The Euler characteristic is therefore
\bea
\chi(\Sigma)
=
V-E+F
&& =
b_{12}+b_{13}+b_{23}-3n+2n
\nonumber \\ &&=
b_{12}+b_{13}+b_{23}-n.
\label{eq:gem-euler}
\eea
For a connected oriented surface, $\chi(\Sigma)=2-2g$, hence
\begin{equation}
g
=
1-\frac{\chi(\Sigma)}{2}
=
1+\frac{n-b_{12}-b_{13}-b_{23}}{2}.
\label{eq:gem-genus}
\end{equation}
In permutation language, $b_{ij}$ is the number of cycles of
$\sigma_i^{-1}\sigma_j$:
\begin{equation}
b_{ij}
=
\text{cyc}(\sigma_i^{-1}\sigma_j).
\label{eq:bij-cycles}
\end{equation}
Thus, a connected $q=3$ multi-invariant has genus
\begin{eqnarray}
g(\sigma_1,\sigma_2,\sigma_3)
&=&
1+\frac{1}{2}\Big(
n-\text{cyc}(\sigma_1^{-1}\sigma_2)
-\text{cyc}(\sigma_1^{-1}\sigma_3)\nonumber\\
&&\qquad\qquad
-\text{cyc}(\sigma_2^{-1}\sigma_3)\Big).
\label{eq:genus-from-permutations}
\end{eqnarray}
For example, for a genus $g$ manifold, we can choose 
\begin{equation}
n=2g+1,
\end{equation}
We will label the $2g+1$ copies as $1,\dots,2g+1$, with the labels understood modulo $n$. We can choose the graph $\Gamma_g$ specified by the permutations
\begin{equation}
\sigma_1(i)=i-1, \quad \sigma_2(i)=i, \quad \sigma_3(i)=i+1 \pmod n~.
\label{eq:standard-permutations}
\end{equation}
This is the graph of the triangulation of $\Sigma_g$ obtained from the $(4g+2)$-gon with opposite sides identified by adding a vertex at its center. The $4g+2$ triangles around the central vertex are alternately black and white, and each pair of opposite sides of the polygon is shared by a black and a white triangle, since $2g+1$ is odd. We number the pairs of opposite sides by $1,\dots,2g+1$ in the order in which one side from each pair is met along a half of the boundary of the polygon, and give the label $i$ to the two triangles adjacent to the pair number $i$. The black triangle $i$ is then glued to the white triangle $i$ along its side on the boundary of the polygon, and to the white triangles $i-1$ and $i+1$ along its two radial sides. With this choice,
$\text{cyc}(\sigma_1^{-1}\sigma_2)$, $\text{cyc}(\sigma_1^{-1}\sigma_3)$ and $
\text{cyc}(\sigma_2^{-1}\sigma_3)$ are all equal to $1$, since $1$ and $2$ are coprime to $2g+1$. Using \eqref{eq:genus-from-permutations}, we can check that this indeed corresponds to a genus $g$ 2-manifold. In the following, we will use the colours red, green and blue to denote the three parties involved in computing the tripartite multi-invariant, with $\sigma_1$, $\sigma_2$, $\sigma_3$ corresponding to $\R$, $\G$, $\B$, respectively. For a genus $g$ surface, the graph consists of $4g+2$ black and white vertices alternately arranged around a circle with the red and blue edges connecting adjacent black and white vertices. The green edge of a black vertex is connected to the green edge of the white vertex placed after $2g+1$ steps clockwise along the circle from the black vertex. For example, the graphs for $g=0,1,2$ are given in Figure  \ref{fig:graphs for sphere and torus}. Note that a 2-torus can be constructed from identifying the opposite sides of a hexagon.
\begin{figure}[h!]
\centering
\begin{tikzpicture}[scale=0.8, every label/.style={font=\footnotesize}]
\begin{scope}[shift={(-4.6,0)}]
\coordinate (W) at (-1,0); \coordinate (B) at (1,0);
\draw[gemR] (W) to[bend left=50] (B);
\draw[gemG] (W) -- (B);
\draw[gemB] (W) to[bend right=50] (B);
\node[gemw,label={[label distance=0pt]180:$1$}] at (W) {}; \node[gemb,label={[label distance=0pt]0:$1$}] at (B) {};
\end{scope}
\begin{scope}[shift={(-1.3,0)}]
\foreach \k in {0,...,5} \coordinate (V\k) at (90+60*\k:1.2);
\draw[gemR] (V0) -- (V1); \draw[gemB] (V1) -- (V2); \draw[gemR] (V2) -- (V3);
\draw[gemB] (V3) -- (V4); \draw[gemR] (V4) -- (V5); \draw[gemB] (V5) -- (V0);
\draw[gemG] (V0) -- (V3); \draw[gemG] (V1) -- (V4); \draw[gemG] (V2) -- (V5);
\foreach \k/\l in {0/1,2/2,4/3} {\pgfmathtruncatemacro{\ang}{90+60*\k} \node[gemb,label={[label distance=-1pt]\ang:$\l$}] at (V\k) {};}
\foreach \k/\l in {1/3,3/1,5/2} {\pgfmathtruncatemacro{\ang}{90+60*\k} \node[gemw,label={[label distance=-1pt]\ang:$\l$}] at (V\k) {};}
\end{scope}
\begin{scope}[shift={(2.6,0)}]
\foreach \k in {0,...,9} \coordinate (U\k) at (90+36*\k:1.5);
\foreach \k/\l in {0/1,2/3,4/5,6/7,8/9} \draw[gemR] (U\k) -- (U\l);
\foreach \k/\l in {1/2,3/4,5/6,7/8,9/0} \draw[gemB] (U\k) -- (U\l);
\foreach \k/\l in {0/5,1/6,2/7,3/8,4/9} \draw[gemG] (U\k) -- (U\l);
\foreach \k/\l in {0/1,2/4,4/2,6/5,8/3} {\pgfmathtruncatemacro{\ang}{90+36*\k} \node[gemb,label={[label distance=-1pt]\ang:$\l$}] at (U\k) {};}
\foreach \k/\l in {1/5,3/3,5/1,7/4,9/2} {\pgfmathtruncatemacro{\ang}{90+36*\k} \node[gemw,label={[label distance=-1pt]\ang:$\l$}] at (U\k) {};}
\end{scope}
\end{tikzpicture}
\caption{The bipartite graphs $\Gamma_g$ of (\ref{eq:standard-permutations}) for the 2-sphere, the 2-torus and the genus 2 surface (left to right), with the labels of the replicas. Here and in the following figures the edges of colors $\R$, $\G$, $\B$ are drawn as solid, dashed and wavy lines, respectively.}
\label{fig:graphs for sphere and torus}
\end{figure}
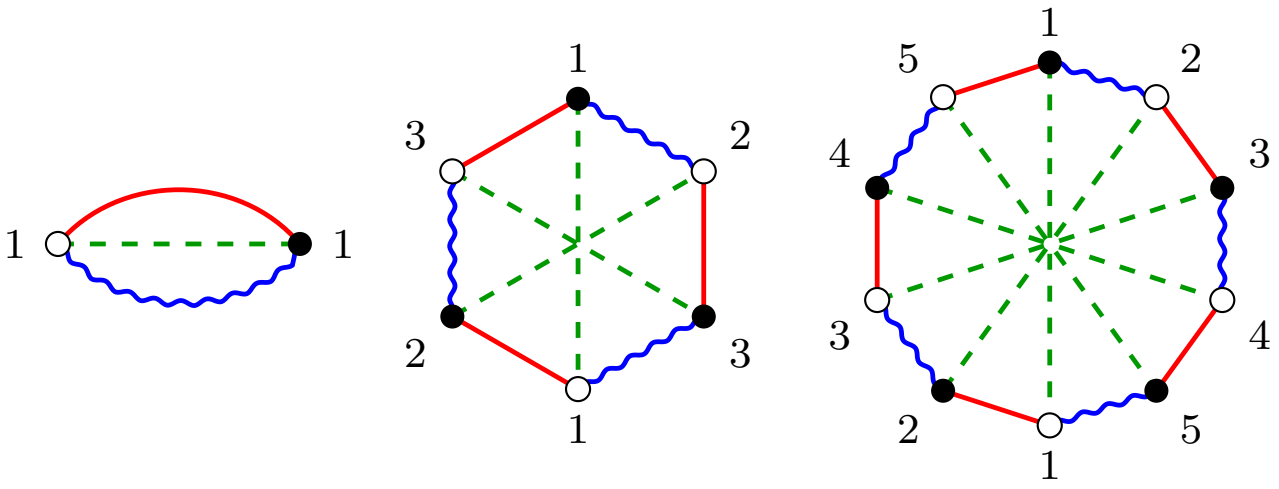

\subsection{$G$-refined multi-invariants and 2-manifolds with $G$-bundles}
\label{sec:g-refined-multi-invariants}

In the previous section, we showed that for every genus $g$ manifold, we can construct a corresponding tripartite entanglement multi-invariant which involves $2g+1$ replicas. To determine the partition function of a $G$-SPT, we also need to equip the 2-manifold with a $G$-bundle. In this section, we will define a $G$-refined multi-invariant corresponding to the choice of a $G$-bundle on the 2-manifold.

Consider the graph $\Gamma_g$ for a genus $g$ manifold $\Sigma_g$. Consider a colouring of the edges of $\Gamma_g$ by assigning a group element 
\begin{equation}
h_{c,a} \in G
\label{eq:edge-labels}
\end{equation}
to the colour $c\in \{\R,\G,\B\}$ edge from black replica $a$ to white replica $\sigma_c(a)$. The $G$-refined multi-invariant is defined as follows. Consider the Hilbert space of the 1d $G$-SPT $\CH$ on a circle partitioned into $3$ parties according to a splitting of the circle into three connected intervals:
\begin{equation}
\mathcal H
=
\mathcal H_{\R} \otimes \CH_{\G} \otimes \CH_{\B} .
\label{eq:party-factorization-g-refined}
\end{equation}
We will assume that the $G$ symmetry of this SPT acts on-site \footnote{For a $G$-SPT, the symmetry $G$ must be anomaly-free. Therefore, the symmetry action can always be disentangled to be on-site \cite{Seifnashri:2025vhf}.}. Therefore, we can consider the decomposition
\begin{equation}
U(h)
=
U_{\R}(h) \otimes U_{\G}(h) \otimes U_{\B}(h)
\qquad
h\in G,
\label{eq:onsite-factorization}
\end{equation}
where $U_c(h)$ acts only on party $c$.  For an exactly symmetric ground
state,
\begin{equation}
U(h)|\psi\rangle
=
|\psi\rangle .
\label{eq:symmetric-ground-state}
\end{equation}
The $G$-refined multi-invariant is defined by inserting the subregion
symmetry $U_c(h_{c,a})$ in that index contraction:
\begin{equation}
\begin{aligned}
\CZ(\{\sigma\},\{h\};|\psi\rangle)
&=
\langle\psi|^{\otimes n}
\bigotimes_{c}
\sigma_c 
\left( \bigotimes_{a=1}^{n} \bigotimes_{c} U_c(h_{c,a})\right)
|\psi\rangle^{\otimes n}.
\end{aligned}
\label{eq:g-refined-multi-invariant}
\end{equation}
The ratio of Eq.~\eqref{eq:g-refined-multi-invariant} to the same contraction
without symmetry insertions is the signal $\CR$ of Eq.~\eqref{eq:intro-signal}.
The conditions on the labels $\{h\}$ under which it detects symmetry-protected
genuine tripartite entanglement, namely that the decoration be \emph{admissible}
and in \emph{balanced} gauge, are formulated for any number of parties in
Section~\ref{sec:signals}, where Theorem~\ref{thm:cancellation} shows that the
ratio then equals one on every layerwise $G$-separable state. For the present
purposes it suffices to know that both conditions hold for the labels used
below: every flat $G$-bundle on $\Sigma_\Gamma$ gives an admissible decoration,
and the balanced gauge is the one of Eq.~\eqref{eq:alpha-gauge}.

Note that our prescription uses $2g+1$ copies of the ground state to compute the $G$-refined tripartite multi-invariant. This should be contrasted with the prescription in \cite{pollmann2012detection} which uses $4g$ copies of the ground state. In this case, the authors determine the SPT by acting with the symmetry operator only on one party. In our construction the symmetry acts a priori on all three parties. However, as we show in Section \ref{sec:single-party-gauge}, one can always choose a gauge in which it acts on a single party. The classification of graph-encoded manifolds (GEMs), that is, of colored graphs encoding triangulated manifolds as above, in dimension two \cite{lins1995gems} shows that $2g+1$ is the minimum number of copies required when using $3$ parties. In general, one can reduce the number of copies  by increasing the number of parties involved in the entanglement and vice-versa. For example, in \cite{Haegeman:2012pex,Shiozaki:2016cim} the torus partition function is computed using a single copy of the ground state, but by using four parties. This should be understood as using the standard description of a torus as a square with opposite sides identified. Since our construction involves triangulations, we construct the torus by identifying the opposite sides of a hexagon as in Figure \ref{fig:coned-hexagon}. 

\subsection{Tripartite entanglement measures for 1+1d SPTs}

\label{sec:single-party-gauge}

Not every choice of the labels (\ref{eq:edge-labels}) corresponds to a $G$-bundle on $\Sigma_\Gamma$, and different choices may correspond to the same bundle. To describe this, let us orient every edge of $\Gamma$ from its white to its black endpoint, and interpret $h_e\equiv h_{c,a}$ as the holonomy of a $G$-connection on $\Gamma$ along the edge $e$. Since $\Gamma$ is the 1-skeleton of the cell decomposition of $\Sigma_\Gamma$ dual to the triangulation, such a connection defines a flat $G$-bundle on $\Sigma_\Gamma$ if and only if the holonomy around every two-colored cycle $(e_1,e_2,\ldots,e_{2k})$ of $\Gamma$ is trivial:
\begin{equation}
h_{e_1}^{\epsilon_1}h_{e_2}^{\epsilon_2}\cdots h_{e_{2k}}^{\epsilon_{2k}}=1,
\label{eq:flatness-dual}
\end{equation}
where $\epsilon_i=+1$ if $e_i$ is traversed along its orientation and $\epsilon_i=-1$ otherwise. Conversely, since any homomorphism $\pi_1(\Sigma_\Gamma)\rightarrow G$ can be realized by a $G$-connection on the 1-skeleton $\Gamma$, any flat $G$-bundle on $\Sigma_\Gamma$ can be represented in this way. The gauge transformations act at the vertices of $\Gamma$: $h_e\rightarrow h_e\,g_a$ for the three edges $e$ adjacent to a black vertex $a$, and $h_e\rightarrow g_b^{-1}h_e$ for the three edges adjacent to a white vertex $b$. The first one amounts to acting by $U(g_a)$ on the ket replica $a$ in (\ref{eq:g-refined-multi-invariant}), the second one to acting by $U(g_b)^\dagger$ on the bra replica $b$, so that the multi-invariant is gauge invariant when (\ref{eq:symmetric-ground-state}) holds.

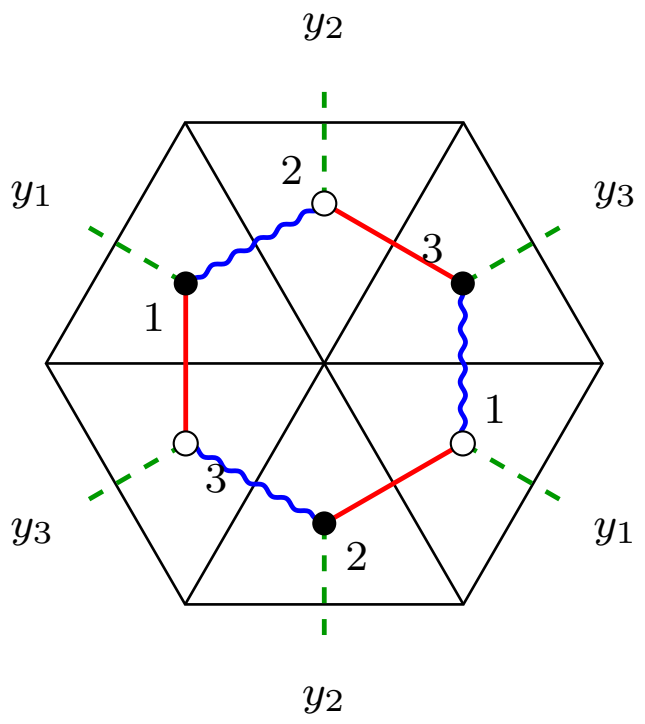
\begin{figure}[h!]
\centering
\begin{tikzpicture}[scale=1.15, every node/.style={font=\footnotesize}]
\foreach \s in {0,...,5} \coordinate (P\s) at (60*\s:1.6);
\coordinate (P6) at (P0);
\coordinate (O) at (0,0);
\foreach \s in {0,...,5} \draw[black, line width=0.5pt] (O) -- (P\s);
\draw[black, line width=0.5pt] (P0) -- (P1) -- (P2) -- (P3) -- (P4) -- (P5) -- cycle;
\foreach \s/\lab in {0/$y_3$,1/$y_2$,2/$y_1$,3/$y_3$,4/$y_2$,5/$y_1$} {
  \pgfmathtruncatemacro{\sn}{\s+1}
  \node at ($(P\s)!0.5!(P\sn)+(60*\s+30:0.55)$) {\lab};
}
\foreach \s in {0,...,5} \coordinate (C\s) at (60*\s+30:0.92);
\foreach \s/\sn in {0/1,2/3,4/5} \draw[gemR] (C\s) -- (C\sn);
\foreach \s/\sn in {1/2,3/4,5/0} \draw[gemB] (C\s) -- (C\sn);
\foreach \s in {0,...,5} \draw[gemG] (C\s) -- (60*\s+30:1.62);
\foreach \s/\r in {0/3,2/1,4/2} {\pgfmathtruncatemacro{\ang}{60*\s+100} \node[gemb,label={[label distance=-2pt]\ang:$\r$}] at (C\s) {};}
\foreach \s/\r in {1/2,3/3,5/1} {\pgfmathtruncatemacro{\ang}{60*\s+100} \node[gemw,label={[label distance=-2pt]\ang:$\r$}] at (C\s) {};}
\end{tikzpicture}
\caption{The triangulation of the torus obtained from the hexagon with opposite sides identified by adding a vertex at its center, and the graph $\Gamma_1$ drawn on it. The black and white dots are the ket and bra replicas, numbered as in (\ref{eq:standard-permutations}), and the colored lines are the edges of $\Gamma_1$: the red and blue ones cross the radial sides, the green ones cross the sides of the hexagon. In the gauge (\ref{eq:single-party-gauge}) only the green edges carry labels, (\ref{eq:x-labels}), indicated next to the corresponding sides.}
\label{fig:coned-hexagon}
\end{figure}

The gauge freedom can be used to concentrate all the labels on the edges of a single color, for any graph $\Gamma$. Indeed, removing the edges of color $\G$ from $\Gamma$ leaves the two-colored subgraph of colors $\R$ and $\B$, which is a disjoint union of cycles, the links of the corresponding vertices of the triangulation of $\Sigma_\Gamma$. On each of these cycles all the labels but one can be set to 1 by gauge transformations at the vertices of the cycle, since the cycle with one edge removed is a tree. The remaining label is then equal to the holonomy around the cycle, which is trivial by (\ref{eq:flatness-dual}). Therefore any flat $G$-bundle on $\Sigma_\Gamma$ admits a gauge in which \footnote{The same argument applies to the GEMs of any dimension $d\geq 3$: removing the edges of one color leaves the disjoint union of the links of the vertices of the triangulation, which are $(d-1)$-spheres and hence simply connected, and a flat connection on a simply connected complex can be gauged to be trivial.}
\begin{equation}
h_{\R,a}=h_{\B,a}=1,\qquad a=1,\ldots,n,
\label{eq:single-party-gauge}
\end{equation}
that is, only the green edges carry non-trivial labels. In this gauge the multi-invariant (\ref{eq:g-refined-multi-invariant}) involves the action of the symmetry on a single party:
\begin{equation}
\CZ(\Gamma,\{h\};|\psi\rangle)
=
\langle\psi|^{\otimes n}
\bigotimes_{c}\sigma_c
\Big(\bigotimes_{a=1}^{n}U_{\G}(h_{\G,a})\Big)
|\psi\rangle^{\otimes n}.
\label{eq:single-party-multi-invariant}
\end{equation}
The residual gauge transformations preserving (\ref{eq:single-party-gauge}) are those which are constant along each $\R\B$ cycle.

Let us now specialize to the graphs $\Gamma_g$ of (\ref{eq:standard-permutations}), see Figure  \ref{fig:coned-hexagon}. Since $\sigma_2$ is the identity, the green edges join the black and white replicas with the same label, and we denote
\begin{equation}
y_i:=h_{\G,i},\qquad i=1,\ldots,2g+1.
\label{eq:x-labels}
\end{equation}
The $\R\B$ subgraph of $\Gamma_g$ is a single cycle of length $2n$, the link of the central vertex of the polygon, so that the residual gauge transformations are the constant ones, $g_a=g_b=g$ for all vertices, under which $y_i\rightarrow g^{-1}y_i\,g$. Geometrically, $y_i$ is the holonomy along the loop which starts at the central vertex of the polygon, leaves the polygon through the side belonging to the black replica $i$ and returns through the opposite side, which belongs to the white replica $i$. The loops $y_1,\ldots,y_{2g+1}$ correspond to the $2g+1$ pairs of opposite sides of the polygon taken in the cyclic order.

It remains to work out the constraints imposed on the labels $y_i$ by the flatness condition (\ref{eq:flatness-dual}) around the $\R\G$ and $\B\G$ cycles, and to relate the labels to the description of the flat bundle by a tuple (\ref{eq:g-bundle-tuple-overview}) of holonomies along the standard generators of $\pi_1(\Sigma_g)$, reviewed in Section \ref{sec:partition functions from Hopf}.  
Traversing each of the $\B\G$ and $\R\G$ cycles in the direction in which the replicas are visited in the increasing order of the labels, the green edges are crossed along their orientation in the first case and against it in the second. Using (\ref{eq:single-party-gauge}), the condition (\ref{eq:flatness-dual}) for the two cycles therefore becomes $y_1y_2\cdots y_{2g+1}=1$ and $y_1^{-1}y_2^{-1}\cdots y_{2g+1}^{-1}=1$, respectively, that is,
\begin{equation}
y_1y_2\cdots y_{2g}\,y_{2g+1}=1,\qquad
y_{2g}y_{2g-1}\cdots y_1\,y_{2g+1}=1.
\label{eq:x-relations}
\end{equation}
The first relation determines $y_{2g+1}$ in terms of the other labels, and the second one is then equivalent to
\begin{equation}
y_1y_2\cdots y_{2g}\,y_1^{-1}y_2^{-1}\cdots y_{2g}^{-1}=1.
\label{eq:polygon-relation}
\end{equation}
This is a presentation of $\pi_1(\Sigma_g)$ with $2g$ generators and a single relation, namely the one associated with the $4g$-gon with the opposite sides identified. Its relation to the standard presentation (\ref{eq:surface-pi1-overview}) is provided by the following identity, valid in the free group generated by $y_1,\ldots,y_{2g}$:
\begin{equation}
y_1y_2\cdots y_{2g}\,y_1^{-1}y_2^{-1}\cdots y_{2g}^{-1}=\prod_{i=1}^{g}[a_i,b_i],
\label{eq:polygon-relation-commutators}
\end{equation}
where
\begin{equation}
a_i:=y_{2i-1}y_{2i},\qquad b_i:=y_{2i+1}y_{2i+2}\cdots y_{2g}\,y_{2i},
\label{eq:standard-generators-from-labels}
\end{equation}
and $b_g=y_{2g}$. The identity follows by induction in $g$ from $y_1y_2\cdots y_{2g}y_1^{-1}\cdots y_{2g}^{-1}=[a_1,b_1]\,y_3\cdots y_{2g}y_3^{-1}\cdots y_{2g}^{-1}$, which is checked by a direct computation. The map (\ref{eq:standard-generators-from-labels}) is invertible,
\begin{eqnarray}
y_{2i-1}&=&a_i\,b_i^{-1}\,a_{i+1}a_{i+2}\cdots a_g,\nonumber\\
y_{2i}&=&\left(a_{i+1}a_{i+2}\cdots a_g\right)^{-1}b_i,
\label{eq:labels-from-standard-generators}
\end{eqnarray}
and therefore defines an automorphism of the free group, which maps the relation (\ref{eq:polygon-relation}) to $\prod_i[a_i,b_i]=1$. It thus induces an isomorphism between the presentation (\ref{eq:polygon-relation}) of $\pi_1(\Sigma_g)$ and the standard one (\ref{eq:surface-pi1-overview}). By the Dehn-Nielsen-Baer theorem, every automorphism of $\pi_1(\Sigma_g)$ is induced by a homeomorphism of $\Sigma_g$. Therefore the loops $a_i$, $b_i$ defined by (\ref{eq:standard-generators-from-labels}) are the images of the standard generators $A_i$, $B_i$ under a homeomorphism of $\Sigma_g$, which moreover preserves the orientation \footnote{An orientation reversing homeomorphism would map the relator to a conjugate of its inverse, since the boundary of the 2-cell attached along it is traversed in the opposite direction, and would change the sign of $f_*[\Sigma_g]$, that is, complex conjugate the partition function. Since (\ref{eq:polygon-relation-commutators}) holds exactly, rather than up to a conjugation of the inverse, the homeomorphism preserves the orientation, and the fundamental class of $\Sigma_g$ is the one used in Section~\ref{sec:partition functions from Hopf}.}. We conclude that, in the gauge (\ref{eq:single-party-gauge}), the labels $y_i$ of the flat $G$-bundle corresponding to a tuple $(a_1,b_1,\ldots,a_g,b_g)$ in (\ref{eq:g-bundle-tuple-overview}) are given by (\ref{eq:labels-from-standard-generators}) together with
\begin{equation}
y_{2g+1}=\left(a_1a_2\cdots a_g\right)^{-1},
\label{eq:last-label}
\end{equation}
where we have used $y_1y_2\cdots y_{2g}=a_1a_2\cdots a_g$. Conversely, the labels determine the tuple by (\ref{eq:standard-generators-from-labels}). The residual gauge transformations $y_i\rightarrow g^{-1}y_ig$ correspond to the simultaneous conjugation (\ref{eq:simultaneous-conjugation}) of the tuple, and the constraint (\ref{eq:polygon-relation}) to $\prod_i[a_i,b_i]=1$.

Combining this with Section \ref{sec:partition functions from Hopf}
, we arrive at the following tripartite entanglement invariants. Let $x=\prod_{\ell=1}^{g_x}[u_\ell,v_\ell]$ be an element of $H_2(BG,\DZ)$ written as in (\ref{eq: x as a product}), and let $a_\ell=\pi(u_\ell)$, $b_\ell=\pi(v_\ell)$. The labels (\ref{eq:labels-from-standard-generators}) and (\ref{eq:last-label}) then define a flat $G$-bundle on $\Sigma_{g_x}$, $f:\Sigma_{g_x}\rightarrow BG$, with $f_*[\Sigma_{g_x}]=x$, so that the partition function of the SPT on it equals $\langle\omega,x\rangle$. In Section \ref{sec:mps-multi-invariants} we show that (\ref{eq:single-party-multi-invariant}) indeed computes the partition function of the SPT, up to a non-universal factor, thus extending the results of \cite{DelZotto:2026fpw,DelZotto:2026dkg} to observables enriched by $G$-backgrounds. The quantity (\ref{eq:single-party-multi-invariant}), which involves $2g_x+1$ copies of the ground state and the action of the symmetry on a single party, is therefore sensitive to the value of the class $[\omega]$ on $x$. Taking $x$ to run over a set of generators of $H_2(BG,\DZ)$, the corresponding finite set of such quantities determines the SPT completely. 
\section{Multi-invariants of MPS realizing SPTs}

\label{sec:mps-multi-invariants}

In this section we show that the $G$-refined multi-invariant (\ref{eq:g-refined-multi-invariant}) of the ground state of a $G$-SPT realized by a matrix product state (MPS), evaluated on a graph $\Gamma$ and a flat $G$-bundle on the corresponding surface $\Sigma_\Gamma$, reproduces the partition function (\ref{eq:SPT partition function explicit}) of the (ungauged) Dijkgraaf-Witten theory $\CT_{G,\omega}$ on $\Sigma_\Gamma$, up to a non-universal factor which does not depend on the $G$-bundle. The argument is the 1+1d symmetry-refined counterpart of the one given in \cite{DelZotto:2026fpw} for the Levin-Wen models. 

Two simple consequences of (\ref{eq:mps-symmetry}) will be used below. First, applying the symmetry to a segment of $N$ consecutive sites only, one obtains 
\begin{eqnarray}
&&\sum_{m_1',\ldots,m_N'}\prod_{j=1}^{N}u(h)_{m_jm'_j}\;A^{m_1'}\cdots A^{m_N'}\nonumber \\
&&\qquad\qquad =\alpha(h)^{N}\,\rho(h)^{-1}\,A^{m_1}\cdots A^{m_N}\,\rho(h),
\label{eq:segment-symmetry}
\end{eqnarray}
see Figure  \ref{fig:segment-symmetry}. Indeed, applying the first line of (\ref{eq:mps-symmetry-graphical}) at each site, the insertions $\rho(h)\rho(h)^{-1}$ on the bonds inside the segment cancel. That is, up to the factor $\alpha(h)^N$, the action of the symmetry on a segment is equivalent to the insertion of $\rho(h)^{-1}$ and $\rho(h)$ on the bonds at its two ends. Second, since $u(h)$ is unitary, the fixed points $\ell$ and $r$ are invariant under the conjugation by $\rho(h)$. To see this, we insert $u(h)^{-1}u(h)=\mathds{1}$ on the physical line in the first equation of (\ref{eq:fixed-points-graphical}), with the external bonds decorated by $\rho(h)$ and $\rho(h)^{-1}$, and apply (\ref{eq:mps-symmetry-graphical}):
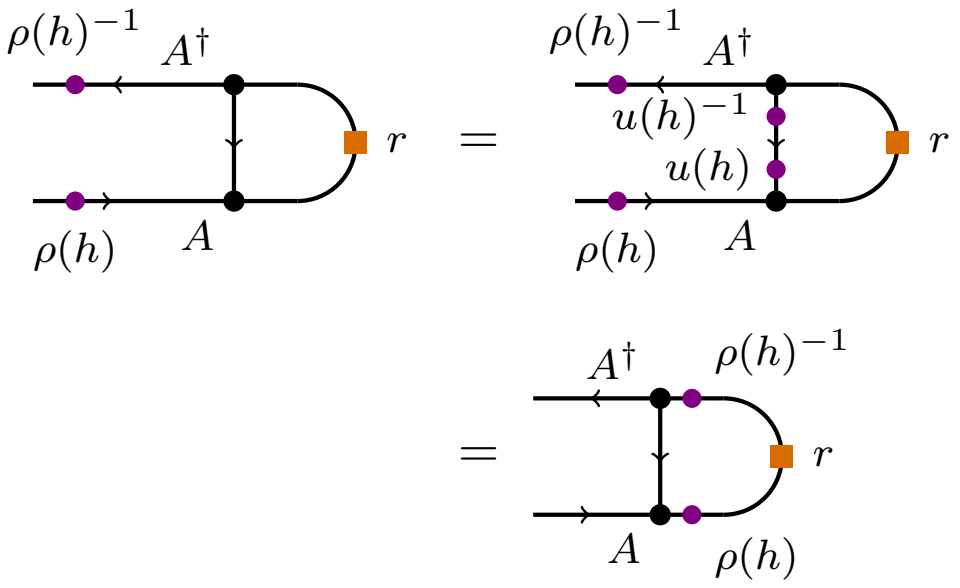
\begin{eqnarray}
\begin{tikzpicture}[mpsdiag]
\mpscap[-1.9]{r}\mpsrung{left}
\node[ins,label={below:$\rho(h)$}] at (-1.5,0) {};
\node[ins,label={above:$\rho(h)^{-1}$}] at (-1.5,1.1) {};
\end{tikzpicture}
&=&
\begin{tikzpicture}[mpsdiag]
\mpscap[-1.9]{r}\mpsrung{left}
\node[ins,label={below:$\rho(h)$}] at (-1.5,0) {};
\node[ins,label={above:$\rho(h)^{-1}$}] at (-1.5,1.1) {};
\node[ins,label={[label distance=-1pt]left:$u(h)^{-1}$}] at (0,0.8) {};
\node[ins,label={[label distance=-1pt]left:$u(h)$}] at (0,0.3) {};
\end{tikzpicture}
\nonumber \\
&=&
\begin{tikzpicture}[mpsdiag]
\mpscap[-1.2]{r}\mpsrung{left}
\node[ins,label={[label distance=-1pt]below right:$\rho(h)$}] at (0.3,0) {};
\node[ins,label={[label distance=-1pt]above right:$\rho(h)^{-1}$}] at (0.3,1.1) {};
\end{tikzpicture}
\label{eq:fixed-point-symmetry}
\end{eqnarray}
By (\ref{eq:fixed-points}), the left-hand side equals $\lambda\,\rho(h)\,r\,\rho(h)^{-1}$, while the right-hand side is the transfer matrix applied to $\rho(h)\,r\,\rho(h)^{-1}$. Since the dominant eigenvector is unique, $\rho(h)\,r\,\rho(h)^{-1}=\theta_r(h)\,r$ for some $\theta_r(h)\in\mathbb{C}^*$. Repeating the argument for $\ell$, one finds $\rho(h)\,\ell\,\rho(h)^{-1}=\theta_\ell(h)\,\ell$. The two constants are inverse to each other. Indeed, inserting $\rho(h)$ and $\rho(h)^{-1}$ in canceling pairs on the two bonds of the closed loop $\mathrm{Tr}(\ell r)$ does not change it,
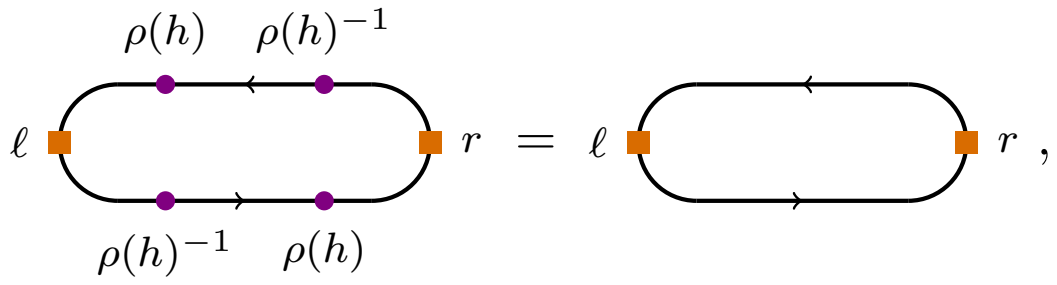
\begin{equation}
\begin{tikzpicture}[mpsdiag]
\draw[bare] (-1.2,1.1) arc (90:270:0.55); \draw[bare] (1.2,0) arc (-90:90:0.55);
\draw[bond at=0.5] (-1.2,0) -- (1.2,0); \draw[bond at=0.5] (1.2,1.1) -- (-1.2,1.1);
\node[fp,label={left:$\ell$}] at (-1.75,0.55) {}; \node[fp,label={right:$r$}] at (1.75,0.55) {};
\node[ins,label={below:$\rho(h)^{-1}$}] at (-0.75,0) {};
\node[ins,label={below:$\rho(h)$}] at (0.75,0) {};
\node[ins,label={above:$\rho(h)^{-1}$}] at (0.75,1.1) {};
\node[ins,label={above:$\rho(h)$}] at (-0.75,1.1) {};
\end{tikzpicture}
=
\begin{tikzpicture}[mpsdiag]
\draw[bare] (-1,1.1) arc (90:270:0.55); \draw[bare] (1,0) arc (-90:90:0.55);
\draw[bond at=0.5] (-1,0) -- (1,0); \draw[bond at=0.5] (1,1.1) -- (-1,1.1);
\node[fp,label={left:$\ell$}] at (-1.55,0.55) {}; \node[fp,label={right:$r$}] at (1.55,0.55) {};
\end{tikzpicture},
\label{eq:theta-loop}
\end{equation}
while evaluating the left-hand side by means of the two relations above gives $\theta_\ell(h)\,\theta_r(h)\,\mathrm{Tr}(\ell r)$. Writing $\theta_r(h)=\theta(h)$ and $\theta_\ell(h)=\theta(h)^{-1}$, we obtain
\begin{equation}
\rho(h)\,r\,\rho(h)^{-1}=\theta(h)\,r,\qquad \rho(h)\,\ell\,\rho(h)^{-1}=\theta(h)^{-1}\,\ell,
\label{eq:fixed-points-commute}
\end{equation}
for all $h\in G$, or, graphically,
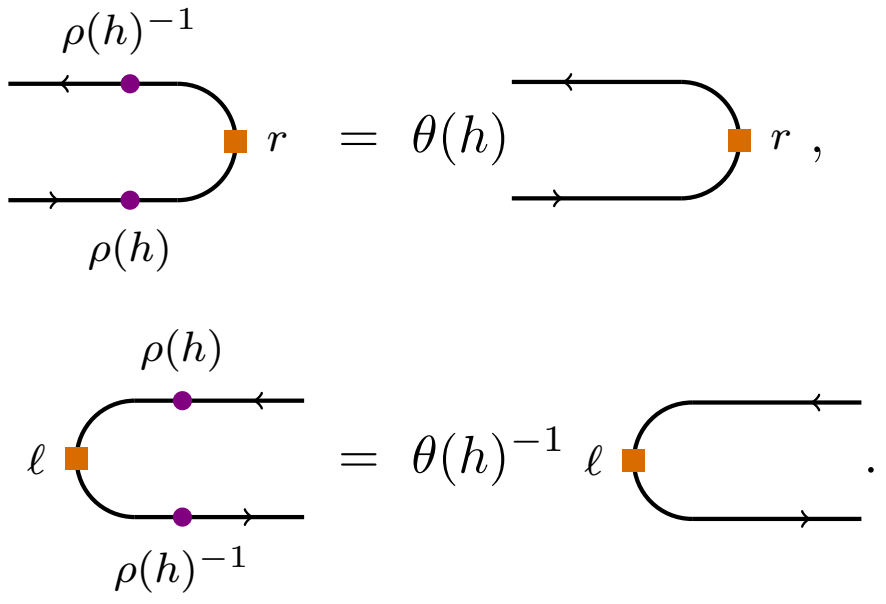
\begin{eqnarray}
\begin{tikzpicture}[mpsdiag]
\mpscap{r}
\node[ins,label={below:$\rho(h)$}] at (0.15,0) {};
\node[ins,label={above:$\rho(h)^{-1}$}] at (0.15,1.1) {};
\end{tikzpicture}
&=&\theta(h)
\begin{tikzpicture}[mpsdiag]
\mpscap{r}
\end{tikzpicture},
\nonumber \\
\begin{tikzpicture}[mpsdiag]
\mpscup{\ell}
\node[ins,label={above:$\rho(h)$}] at (-0.15,1.1) {};
\node[ins,label={below:$\rho(h)^{-1}$}] at (-0.15,0) {};
\end{tikzpicture}
&=&\theta(h)^{-1}
\begin{tikzpicture}[mpsdiag]
\mpscup{\ell}
\end{tikzpicture}.
\label{eq:fixed-points-commute-graphical}
\end{eqnarray}
That is, the caps and cups are invariant under the conjugation by $\rho(h)$ up to the factors $\theta(h)^{\pm1}$. Applying (\ref{eq:fixed-points-commute}) twice and using (\ref{eq:projective-rep}), one finds $\theta(g)\theta(h)=\theta(gh)$, so that $\theta$ is a one-dimensional representation of $G$. In particular, $\theta(h)$ cancels between $r$ and $\ell$ whenever they enter through the product $r\ell$, which commutes with $\rho(h)$\footnote{In fact, taking the trace of the first equation in (\ref{eq:fixed-points-commute}) and using $\mathrm{Tr}\,r\neq 0$ gives $\theta(h)=1$. We keep $\theta(h)$ explicit, since the argument below does not rely on this.}.

\begin{figure}[h!]
\centering
\begin{tikzpicture}[scale=0.58, every node/.style={font=\footnotesize}]
\begin{scope}
\draw[thick,-latex] (-0.9,0) -- (4.4,0);
\foreach \x in {-0.5,3.9} \draw[thick] (\x,0) -- (\x,0.8);
\foreach \x in {0.4,1.3,2.2,3.1} {\draw[thick] (\x,0) -- (\x,0.8); \fill[violet] (\x,0.45) circle (2.2pt);}
\node[violet] at (0.4,1.2) {$u(h)$};
\draw[decorate,decoration={brace,mirror,amplitude=3pt}] (0.2,-0.25) -- (3.3,-0.25) node[midway,below=2pt] {$N$};
\end{scope}
\node at (5.6,0.35) {$=\ \alpha(h)^{N}$};
\begin{scope}[shift={(7.9,0)}]
\draw[thick,-latex] (-0.9,0) -- (4.4,0);
\foreach \x in {-0.5,0.4,1.3,2.2,3.1,3.9} \draw[thick] (\x,0) -- (\x,0.8);
\fill[violet] (-0.05,0) circle (2.5pt); \node at (-0.05,-0.55) {$\rho(h)^{-1}$};
\fill[violet] (3.55,0) circle (2.5pt); \node at (3.55,-0.55) {$\rho(h)$};
\end{scope}
\end{tikzpicture}
\caption{The MPS (\ref{eq:mps}) is a chain of tensors $A^m$ with the bond indices (horizontal line) contracted along the chain and the physical indices (vertical lines) free. The action of the symmetry on a segment of $N$ consecutive sites, (\ref{eq:segment-symmetry}), is equivalent, up to the factor $\alpha(h)^N$, to the insertion of $\rho(h)^{-1}$ and $\rho(h)$ on the bonds at the two ends of the segment.}
\label{fig:segment-symmetry}
\end{figure}
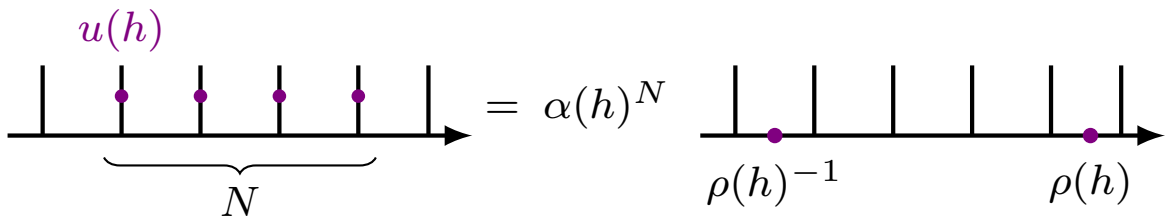

A special case is the RG fixed point MPS \cite{Shiozaki:2016cim,kapustin2017topological}. The local Hilbert space is $V^*\otimes V$, on which $G$ acts by $u(h)=\bar{\rho}(h)\otimes\rho(h)$, so that $\alpha\equiv1$, and $A^{(ab)}_{cd}=\delta_{ac}\delta_{bd}/\sqrt{D}$, so that $|\psi\rangle$ is the product of maximally entangled pairs on the links of the chain. In this case $E=|r)(\ell|$ exactly, with $\lambda=1$ and $\ell=r=\mathds{1}/\sqrt{D}$, so that (\ref{eq:transfer-matrix-limit}) holds with $\xi=0+$ for any $N\geq 1$. For $D = 2$, $G = \DZ_2 \times \DZ_2$ and one site per party, this is the state of Figure \ref{fig:bell-triangle}.

\subsection{Replica network for a graph $\Gamma$}

\label{sec:replica-network}

Consider the periodic chain divided into three intervals $I_{\R}$, $I_{\G}$, $I_{\B}$ of $N_{\R}$, $N_{\G}$, $N_{\B}$ consecutive sites, which define the three parties in (\ref{eq:party-factorization-g-refined}). It is convenient to think of the circle on which the chain lives as the boundary of a triangle whose three sides are the three intervals. In this way each ket replica $|\psi\rangle$ becomes a triangle with the MPS running along its boundary, and each bra replica $\langle\psi|$ becomes a triangle of the opposite orientation, cf. \cite{DelZotto:2026fpw}. Let $\Gamma$ be a connected $3$-regular bipartite graph with edges colored by $\R$, $\G$, $\B$, with $n$ black and $n$ white vertices, and let $\Sigma_\Gamma$ be the closed surface obtained by gluing the corresponding $2n$ triangles along their sides, as reviewed in the previous section. We denote by $K_\Gamma$ the resulting triangulation of $\Sigma_\Gamma$. Its triangles, sides and vertices are respectively the vertices, edges and two-colored cycles of $\Gamma$. We fix the orientation of $\Sigma_\Gamma$ such that the MPS of a bra replica runs counterclockwise along the boundary of its (white) triangle, and hence the MPS of a ket replica runs clockwise along the boundary of its (black) triangle\footnote{With the opposite orientation the partition function in (\ref{eq:main-result}) below is replaced by its complex conjugate.}.

The multi-invariant (\ref{eq:g-refined-multi-invariant}) is then the tensor network shown in Figure  \ref{fig:mps-replica} (a). Namely, for each edge $e$ of $\Gamma$ of color $c$, joining the black vertex $a$ with the white vertex $\sigma_c(a)$, the physical indices of the party $c$ of the ket replica $a$ are contracted with those of the bra replica $\sigma_c(a)$, with the operator $u(h_e)$, $h_e\equiv h_{c,a}$, inserted on each of the $N_c$ sites of the interval $I_c$. We denote the result by $\CZ(\Gamma,\{h\};|\psi\rangle)$.

As explained in Section \ref{sec:single-party-gauge}, we orient the edges of $\Gamma$ from their white to their black endpoints, and the labels $h_e\equiv h_{c,a}$ define a flat $G$-bundle on $\Sigma_\Gamma$ when the flatness condition (\ref{eq:flatness-dual}) holds around every two-colored cycle of $\Gamma$. Under the gauge transformations $h_e\rightarrow h_e\,g_a$ at a black vertex $a$ and $h_e\rightarrow g_b^{-1}h_e$ at a white vertex $b$, which amount to acting by $U(g_a)$ on the ket replica $a$ and by $U(g_b)^\dagger$ on the bra replica $b$, the multi-invariant $\CZ(\Gamma,\{h\};|\psi\rangle)$ is multiplied by $\alpha(g_a)^{L}$ and $\alpha(g_b)^{-L}$, respectively. In particular, it is gauge invariant when (\ref{eq:symmetric-ground-state}) holds.

Let us discuss the role of the one-dimensional representation $\alpha$ in (\ref{eq:mps-symmetry}) in more detail. By (\ref{eq:segment-symmetry}), the operator $u(h_e)$ inserted along an edge $e$ of color $c$ contributes the factor $\alpha(h_e)^{N_c}$, so that altogether the multi-invariant contains the factor
\begin{equation}
\prod_{c\in\{\R,\G,\B\}}\alpha(h_c)^{N_c},\qquad h_c:=\prod_{e\text{ of color }c}h_e~,
\label{eq:alpha-factor}
\end{equation}
where the order of the factors in $h_c$ is irrelevant, since $\alpha$ factors through the abelianization $G\rightarrow G_{\text{ab}}$. This factor is not topological. However, it can be removed by a choice of gauge. Indeed, under a gauge transformation the class $[h_c]\in G_{\text{ab}}$ is multiplied by $\prod_a[g_a]\prod_b[g_b]^{-1}$, which is the same for all three colors. On the other hand, for a flat connection the classes $[h_c]$ coincide for all colors. To see this, note that in a two-colored cycle of colors $c$ and $c'$ the vertices alternate between black and white, so that all the edges of color $c$ are traversed along their orientation and all the edges of color $c'$ against it, or vice versa. The abelianization of (\ref{eq:flatness-dual}) therefore equates the product of the classes $[h_e]$ over the edges of color $c$ in the cycle with that over the edges of color $c'$. Taking the product over all the two-colored cycles of colors $c,c'$, which contain each edge of these colors exactly once, one obtains $[h_c]=[h_{c'}]$. Consequently, one can always choose the gauge such that
\begin{equation}
[h_{\R}]=[h_{\G}]=[h_{\B}]=1\in G_{\text{ab}}~,
\label{eq:alpha-gauge}
\end{equation}
for example by performing a gauge transformation at a single vertex with $g$ projecting to $[h_c]^{-1}\in G_{\text{ab}}$. Alternatively, note that, since the classes $[h_c]$ coincide, the factor (\ref{eq:alpha-factor}) equals $\alpha(h_c)^{L}$ for any color $c$, which is the eigenvalue of $U(h_c)$ on $|\psi\rangle$. It is therefore trivial in any gauge if the ground state is invariant under the symmetry, $U(h)|\psi\rangle=|\psi\rangle$ for all $h\in G$, cf. (\ref{eq:symmetric-ground-state}), rather than invariant up to a phase. Note that for the graphs $\Gamma_g$ the single-party gauge (\ref{eq:single-party-gauge}) of Section \ref{sec:single-party-gauge} satisfies (\ref{eq:alpha-gauge}), since the product of the labels $y_i$ is trivial in $G_{\text{ab}}$ by (\ref{eq:x-relations}). In what follows we assume that either the labels $\{h_e\}$ satisfy (\ref{eq:alpha-gauge}) or the ground state is invariant, so that the factor (\ref{eq:alpha-factor}) is trivial.

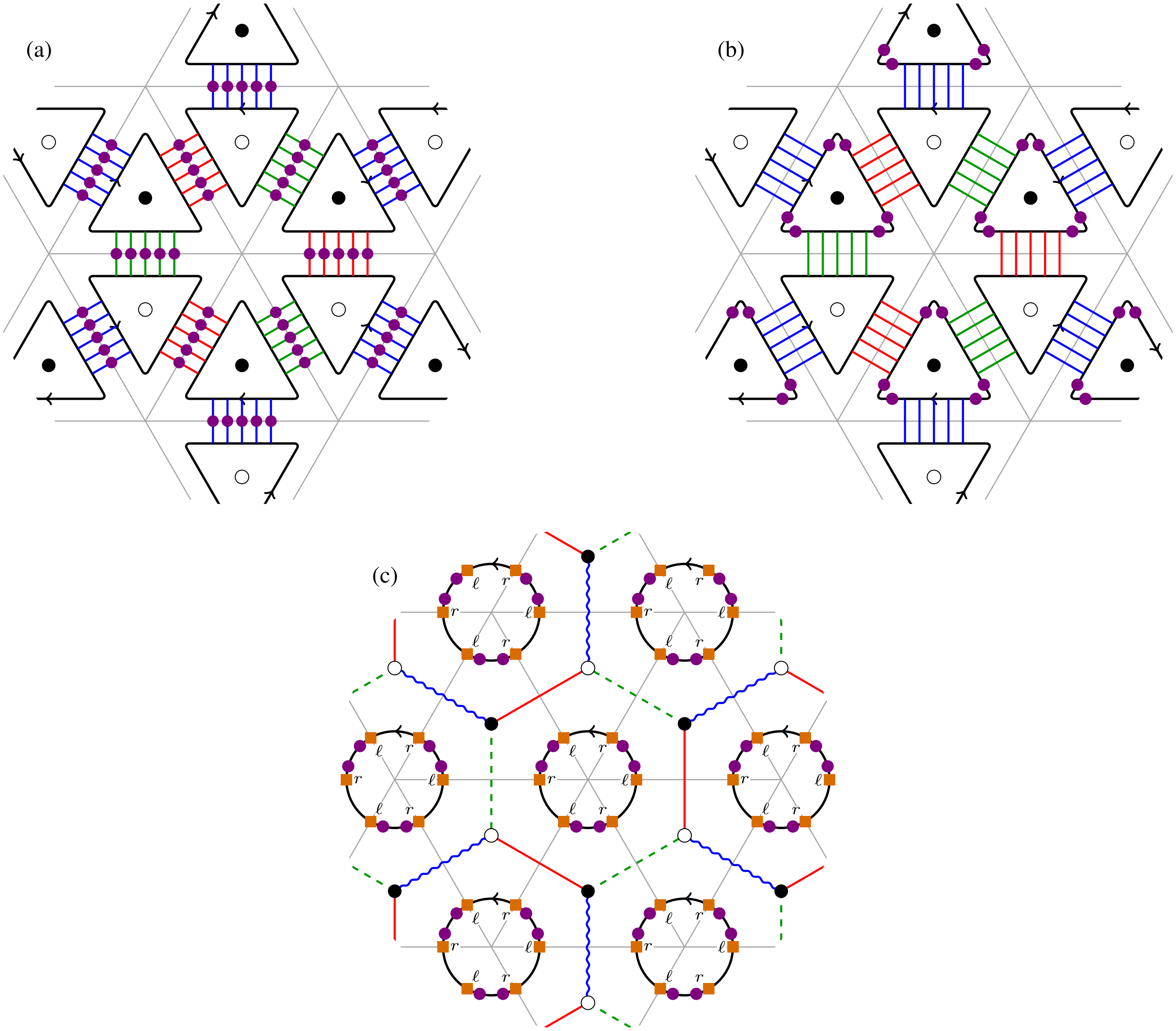
\begin{figure*}[t!]
\centering
\begin{tikzpicture}[scale=1.45,
  loop/.style={line width=1pt, rounded corners=2.5pt, postaction={decorate, decoration={markings, mark=at position 0.5 with {\arrow[scale=1.0]{>}}}}},
  tri/.style={gray!70, line width=0.5pt},
  rung/.style={line width=0.9pt}]
\begin{scope}
\clip (0,0) circle (2.6);
\foreach \k in {0,...,5} {
  \draw[tri] (0,0) -- (60*\k:2);
  \draw[tri] (60*\k:2) -- (60*\k+60:2);
  \draw[tri] (60*\k:2) -- ($(60*\k:2)+(60*\k+60:2)$);
  \draw[tri] (60*\k+60:2) -- ($(60*\k:2)+(60*\k+60:2)$);
}
\foreach \k in {0,2,4} {
  \coordinate (C) at (60*\k+30:1.1547);
  \draw[loop] ($(C)!0.6!(0,0)$) -- ($(C)!0.6!(60*\k+60:2)$) -- ($(C)!0.6!(60*\k:2)$) -- cycle;
  \fill (C) circle (2pt);
}
\foreach \k in {1,3,5} {
  \coordinate (C) at (60*\k+30:1.1547);
  \draw[loop] ($(C)!0.6!(0,0)$) -- ($(C)!0.6!(60*\k:2)$) -- ($(C)!0.6!(60*\k+60:2)$) -- cycle;
  \draw[fill=white] (C) circle (2pt);
}
\foreach \k in {0,2,4} {
  \coordinate (C) at (60*\k+30:2.3094);
  \draw[loop] ($(C)!0.6!(60*\k:2)$) -- ($(C)!0.6!(60*\k+30:3.4641)$) -- ($(C)!0.6!(60*\k+60:2)$) -- cycle;
  \draw[fill=white] (C) circle (2pt);
}
\foreach \k in {1,3,5} {
  \coordinate (C) at (60*\k+30:2.3094);
  \draw[loop] ($(C)!0.6!(60*\k:2)$) -- ($(C)!0.6!(60*\k+60:2)$) -- ($(C)!0.6!(60*\k+30:3.4641)$) -- cycle;
  \fill (C) circle (2pt);
}
\foreach \k in {0,2,4} \foreach \s in {0.7,0.85,1.0,1.15,1.3} {
  \draw[rung,red] ($(60*\k:\s)+(60*\k+90:0.23)$) -- ($(60*\k:\s)+(60*\k-90:0.23)$);
  \fill[violet] (60*\k:\s) circle (1.7pt);
}
\foreach \k in {1,3,5} \foreach \s in {0.7,0.85,1.0,1.15,1.3} {
  \draw[rung,green!60!black] ($(60*\k:\s)+(60*\k+90:0.23)$) -- ($(60*\k:\s)+(60*\k-90:0.23)$);
  \fill[violet] (60*\k:\s) circle (1.7pt);
}
\foreach \k in {0,...,5} \foreach \t in {-0.3,-0.15,0,0.15,0.3} {
  \draw[rung,blue] ($(60*\k+30:1.7321)+(60*\k+120:\t)+(60*\k+30:0.23)$) -- ($(60*\k+30:1.7321)+(60*\k+120:\t)+(60*\k+30:-0.23)$);
  \fill[violet] ($(60*\k+30:1.7321)+(60*\k+120:\t)$) circle (1.7pt);
}
\end{scope}
\node at (-2.1,2.1) {(a)};
\end{tikzpicture}
\hfill
\begin{tikzpicture}[scale=1.45,
  loop/.style={line width=1pt, rounded corners=2.5pt, postaction={decorate, decoration={markings, mark=at position 0.5 with {\arrow[scale=1.0]{>}}}}},
  tri/.style={gray!70, line width=0.5pt},
  rung/.style={line width=0.9pt}]
\begin{scope}
\clip (0,0) circle (2.6);
\foreach \k in {0,...,5} {
  \draw[tri] (0,0) -- (60*\k:2);
  \draw[tri] (60*\k:2) -- (60*\k+60:2);
  \draw[tri] (60*\k:2) -- ($(60*\k:2)+(60*\k+60:2)$);
  \draw[tri] (60*\k+60:2) -- ($(60*\k:2)+(60*\k+60:2)$);
}
\foreach \k in {0,2,4} {
  \coordinate (C) at (60*\k+30:1.1547);
  \coordinate (QO) at ($(C)!0.6!(0,0)$);
  \coordinate (QA) at ($(C)!0.6!(60*\k+60:2)$);
  \coordinate (QB) at ($(C)!0.6!(60*\k:2)$);
  \draw[loop] (QO) -- (QA) -- (QB) -- cycle;
  \fill (C) circle (2pt);
  \foreach \p/\q in {QO/QA, QA/QB, QB/QO} {
    \fill[violet] ($(\p)!0.14!(\q)$) circle (1.8pt);
    \fill[violet] ($(\p)!0.86!(\q)$) circle (1.8pt);
  }
}
\foreach \k in {1,3,5} {
  \coordinate (C) at (60*\k+30:1.1547);
  \draw[loop] ($(C)!0.6!(0,0)$) -- ($(C)!0.6!(60*\k:2)$) -- ($(C)!0.6!(60*\k+60:2)$) -- cycle;
  \draw[fill=white] (C) circle (2pt);
}
\foreach \k in {0,2,4} {
  \coordinate (C) at (60*\k+30:2.3094);
  \draw[loop] ($(C)!0.6!(60*\k:2)$) -- ($(C)!0.6!(60*\k+30:3.4641)$) -- ($(C)!0.6!(60*\k+60:2)$) -- cycle;
  \draw[fill=white] (C) circle (2pt);
}
\foreach \k in {1,3,5} {
  \coordinate (C) at (60*\k+30:2.3094);
  \coordinate (QO) at ($(C)!0.6!(60*\k:2)$);
  \coordinate (QA) at ($(C)!0.6!(60*\k+60:2)$);
  \coordinate (QB) at ($(C)!0.6!(60*\k+30:3.4641)$);
  \draw[loop] (QO) -- (QA) -- (QB) -- cycle;
  \fill (C) circle (2pt);
  \foreach \p/\q in {QO/QA, QA/QB, QB/QO} {
    \fill[violet] ($(\p)!0.14!(\q)$) circle (1.8pt);
    \fill[violet] ($(\p)!0.86!(\q)$) circle (1.8pt);
  }
}
\foreach \k in {0,2,4} \foreach \s in {0.7,0.85,1.0,1.15,1.3} {
  \draw[rung,red] ($(60*\k:\s)+(60*\k+90:0.23)$) -- ($(60*\k:\s)+(60*\k-90:0.23)$);
}
\foreach \k in {1,3,5} \foreach \s in {0.7,0.85,1.0,1.15,1.3} {
  \draw[rung,green!60!black] ($(60*\k:\s)+(60*\k+90:0.23)$) -- ($(60*\k:\s)+(60*\k-90:0.23)$);
}
\foreach \k in {0,...,5} \foreach \t in {-0.3,-0.15,0,0.15,0.3} {
  \draw[rung,blue] ($(60*\k+30:1.7321)+(60*\k+120:\t)+(60*\k+30:0.23)$) -- ($(60*\k+30:1.7321)+(60*\k+120:\t)+(60*\k+30:-0.23)$);
}
\end{scope}
\node at (-2.1,2.1) {(b)};
\end{tikzpicture}
\\[2ex]
\begin{tikzpicture}[scale=1.45,
  tri/.style={gray!70, line width=0.5pt},
  every label/.style={font=\scriptsize, fill=white, inner sep=0.3pt}]
\begin{scope}
\clip (0,0) circle (2.6);
\foreach \k in {0,...,5} {
  \draw[tri] (0,0) -- (60*\k:2);
  \draw[tri] (60*\k:2) -- (60*\k+60:2);
  \draw[tri] (60*\k:2) -- ($(60*\k:2)+(60*\k+60:2)$);
  \draw[tri] (60*\k+60:2) -- ($(60*\k:2)+(60*\k+60:2)$);
}
\foreach \k in {0,2,4} \draw[gemR] (60*\k-30:1.1547) -- (60*\k+30:1.1547);
\foreach \k in {1,3,5} \draw[gemG] (60*\k-30:1.1547) -- (60*\k+30:1.1547);
\foreach \k in {0,...,5} \draw[gemB] (60*\k+30:1.1547) -- (60*\k+30:2.3094);
\foreach \k in {0,2,4} {
  \draw[gemR] (60*\k+30:2.3094) -- ($2*(60*\k+30:2.3094)-(60*\k+60:2)$);
  \draw[gemG] (60*\k+30:2.3094) -- ($2*(60*\k+30:2.3094)-(60*\k:2)$);
}
\foreach \k in {1,3,5} {
  \draw[gemG] (60*\k+30:2.3094) -- ($2*(60*\k+30:2.3094)-(60*\k+60:2)$);
  \draw[gemR] (60*\k+30:2.3094) -- ($2*(60*\k+30:2.3094)-(60*\k:2)$);
}
\foreach \k in {0,2,4} { \fill (60*\k+30:1.1547) circle (2pt); \draw[fill=white] (60*\k+30:2.3094) circle (2pt); }
\foreach \k in {1,3,5} { \draw[fill=white] (60*\k+30:1.1547) circle (2pt); \fill (60*\k+30:2.3094) circle (2pt); }
\foreach \a/\r in {0/0, 0/2, 60/2, 120/2, 180/2, 240/2, 300/2} {
  \draw[line width=1pt, postaction={decorate, decoration={markings, mark=at position 0.25 with {\arrow[scale=1.0]{>}}}}] (\a:\r) circle (0.5);
  \foreach \b in {30,150,270} {
    \fill[violet] ($(\a:\r)+(\b-14:0.5)$) circle (1.8pt);
    \fill[violet] ($(\a:\r)+(\b+14:0.5)$) circle (1.8pt);
  }
  \foreach \c/\d in {0/180,120/300,240/60} \node[fp, minimum size=4.8pt, label={[label distance=0pt]\d:$\ell$}] at ($(\a:\r)+(\c:0.5)$) {};
  \foreach \c/\d in {60/240,180/0,300/120} \node[fp, minimum size=4.8pt, label={[label distance=0pt]\d:$r$}] at ($(\a:\r)+(\c:0.5)$) {};
}
\end{scope}
\node at (-2.1,2.1) {(c)};
\end{tikzpicture}
\caption{(a) The tensor network computing $\CZ(\Gamma,\{h\};|\psi\rangle)$, shown in the vicinity of a vertex $v$ of $K_\Gamma$ with $k_v=3$. The thin gray lines are the sides of the triangles of $K_\Gamma$, the black (white) dots are the ket (bra) replicas, and the closed black curves are the corresponding MPS. The colored rungs are the contractions of the physical indices of the parties $\R$, $\G$, $\B$ across the sides, with the operators $u(h_e)$ (violet dots) inserted. (b) The same network after the operators $u(h_e)$ are traded for the insertions of $\rho(h_e)^{\pm1}$ on the bonds of the ket replicas at the two ends of each side, according to (\ref{eq:segment-symmetry}). (c) In the limit of large $N_c$ the ladders along the sides are replaced by the caps $r$ and the cups $\ell$ (\ref{eq:transfer-matrix-limit}), shown as orange squares, and the network reduces to the product of the loops (\ref{eq:vertex-loop}), one for each vertex of $K_\Gamma$. The edges of the graph $\Gamma$, joining the replicas across the sides, are also shown.}
\label{fig:mps-replica}
\end{figure*}

\subsection{Large size limit}

\label{sec:large-size-limit}

Using (\ref{eq:segment-symmetry}) for each edge $e$ of $\Gamma$, the operators $u(h_e)$ can be removed from the network at the cost of inserting $\rho(h_e)^{-1}$ and $\rho(h_e)$ on the bond of the ket replica at the two ends of the corresponding side, Figure  \ref{fig:mps-replica} (b). The contraction of the physical indices along a side of color $c$ then produces the transfer matrix $E^{N_c}$. In the limit $N_c\gg\xi$, by (\ref{eq:transfer-matrix-limit}), the latter factorizes into the cap $r$ joining the bonds of the ket and bra replicas at one end of the side, the cup $\ell$ at the other end, and the factor $\lambda^{N_c}$. After this replacement the network falls apart into a product of closed loops, one for each vertex $v$ of $K_\Gamma$, Figure  \ref{fig:mps-replica} (c). 

Going around $v$ counterclockwise, starting inside a ket triangle, the loop passes alternately through the ket and bra triangles adjacent to $v$, crossing the sides $e_1,e_2,\ldots,e_{2k_v}$ of the corresponding two-colored cycle of $\Gamma$ in this order. Let $\epsilon_i=\pm1$ be the signs defined in (\ref{eq:flatness-dual}) for this traversal, and let
\begin{equation}
R_i:=\rho(h_{e_i})^{\epsilon_i},\qquad i=1,\ldots,2k_v.
\label{eq:R-def}
\end{equation}
According to Figure  \ref{fig:segment-symmetry}, the bond of the ket triangle at the corner then carries $\rho(h_{e_i})\rho(h_{e_{i+1}})^{-1}=R_iR_{i+1}$ (for even $i$) since its orientation is aligned with the traversal. The bonds of the bra triangles carry no insertions, while the caps and cups contribute $r$ and $\ell$. Therefore, the loop is
\begin{eqnarray}
&& \mathrm{Tr}\Big[R_1\,r\ell\,R_2R_3\,r\ell\,R_4R_5\,r\ell\,\cdots \nonumber \\
&& \qquad\qquad \cdots\,R_{2k_v-2}R_{2k_v-1}\,r\ell\,R_{2k_v}\Big] \nonumber \\
&& \qquad\qquad\qquad\qquad =\phi_v\,\mathrm{Tr}\left[(r\ell)^{k_v}\right].
\label{eq:vertex-loop}
\end{eqnarray}
Here we have used (\ref{eq:fixed-points-commute}) to move the pairs $r\ell$ next to each other, which produces no factors of $\theta$ since $\rho(h)\,r\ell\,\rho(h)^{-1}=r\ell$, and the flatness condition (\ref{eq:flatness-dual}) to conclude that the product of the remaining matrices is proportional to the identity:
\begin{equation}
R_1R_2\cdots R_{2k_v}=\phi_v\,\mathds{1}.
\label{eq:vertex-phase-def}
\end{equation}
Indeed, $\rho(h)^{-1}$ is proportional to $\rho(h^{-1})$ by (\ref{eq:projective-rep}), so that the left-hand side is proportional to $\rho$ of the holonomy around $v$. 

The phase $\phi_v$ is the weight of the $2k_v$-gon $P_v$ dual to $v$ in the polygonal formulation of the state sum (\ref{eq:SPT partition function explicit}). Namely, consider a polygon $P$ whose sides are oriented and labeled by group elements $h_e$, such that the holonomy around $P$ is trivial, and let $\phi_P\in U(1)$ be defined by
\begin{equation}
\prod_{e\in\partial P}\rho(h_e)^{\epsilon_e}=\phi_P\,\mathds{1},
\label{eq:polygon-weight}
\end{equation}
where the product is taken in the counterclockwise order along $\partial P$, and $\epsilon_e=\pm1$ according to whether the side $e$ is traversed along or against its orientation. Note that (\ref{eq:polygon-weight}) uses $\rho(h_e)^{-1}$, rather than $\rho(h_e^{-1})$, for the sides traversed against their orientation. The phase $\phi_P$ is independent of the starting point of the product and has the following two properties. First, $\phi_P$ is multiplicative under subdivision. Let $w$ be a point in the interior of $P$, join it to the corners $p_0,\ldots,p_{m-1}$ of $P$, with $p_m\equiv p_0$, by edges oriented away from $w$, and label the edge $wp_j$ by the holonomy $g_j$ along $\partial P$ from $p_0$ to $p_j$, with $g_0=1$. The holonomy around each triangle $(w,p_j,p_{j+1})$ is then trivial, and since each edge $wp_j$ is traversed along its orientation in one of the two adjacent triangles and against it in the other, the factors $\rho(g_j)$ and $\rho(g_j)^{-1}$ cancel in the product of the left-hand sides of (\ref{eq:polygon-weight}) for the $m$ triangles, which is therefore equal to $\phi_P\,\mathds{1}$. Second, for a triangle $[ijk]$ with a branching structure, with the sides labeled as in (\ref{eq:state-sum-edge-label}) and (\ref{eq:state-sum-flatness}), the relation $\rho(h_{ij})\rho(h_{jk})=\omega(h_{ij},h_{jk})\rho(h_{ik})$ gives $\phi_{[ijk]}=\omega(h_{ij},h_{jk})^{\epsilon(\Delta)}$, that is, the weight of the triangle in (\ref{eq:SPT partition function explicit}). Subdividing each polygon $P_v$ in this way, we obtain a triangulation of $\Sigma_\Gamma$ which has a branching structure for any orientation of the edges of $\Gamma$, since the new vertex $w$ is a source in every triangle. Applying the two properties, we conclude that
\begin{equation}
\prod_{v}\phi_v=\langle \omega,f_*[\Sigma_\Gamma]\rangle=Z_{G,[\omega]}(\Sigma_\Gamma,f),
\label{eq:product-of-phases}
\end{equation}
where $f:\Sigma_\Gamma\rightarrow BG$ is the map corresponding to the flat bundle $\{h_e\}$. Note that only the product of the phases $\phi_v$ is independent of the choice of the phases of $\rho(h)$, since each $h_e$ enters the loops at the two ends of the side $e$ via $\rho(h_e)$ and $\rho(h_e)^{-1}$, respectively. Similarly, the individual $\phi_v$ change under the gauge transformations, exactly as the weights of the individual triangles in (\ref{eq:SPT partition function explicit}) do.

Collecting all the factors, we arrive at
\begin{equation}
\boxed{\;
\begin{aligned}
\CZ(\Gamma,\{h\};|\psi\rangle)&=Z_{G,[\omega]}(\Sigma_\Gamma,f)\;\lambda^{nL}\prod_{v}\mathrm{Tr}\left[(r\ell)^{k_v}\right]\\
&\quad\times\left(1+O(e^{-N_{\min}/\xi})\right)
\end{aligned}
\;}
\label{eq:main-result}
\end{equation}
where $N_{\min}=\min(N_{\R},N_{\G},N_{\B})$, the product is over the vertices of $K_\Gamma$, and we have used that $\Gamma$ has $n$ edges of each color, so that the total length of the sides of $K_\Gamma$ is $n(N_{\R}+N_{\G}+N_{\B})=nL$. Several comments are in order.

First, the factor $\lambda^{nL}$ is due to the normalization of the state: $\langle\psi|\psi\rangle=\mathrm{Tr}\,E^L=\lambda^L(1+O(e^{-L/\xi}))$. It disappears if $|\psi\rangle$ is normalized. In a gauge where (\ref{eq:alpha-gauge}) is not satisfied, the right-hand side of (\ref{eq:main-result}) is in addition multiplied by the factor (\ref{eq:alpha-factor}). 

Second, since the spectrum of $r\ell$ is the entanglement spectrum of a half-line \cite{perez2007matrix,pollmann2012detection}, $\mathrm{Tr}[(r\ell)^k]=\mathrm{Tr}\,\varrho_{\text{half}}^{\,k}$ is the $k$-th moment of the reduced density matrix $\varrho_{\text{half}}$ of a half-line. The non-universal factor in (\ref{eq:main-result}) is thus a product of R\'enyi-type moments of the bipartite entanglement spectrum, one for each vertex of $K_\Gamma$, in agreement with the general structure found in \cite{DelZotto:2026fpw}. It does not depend on the $G$-bundle.

Third, as a consequence, the partition function of the SPT can be extracted as the ratio
\begin{equation}
\boxed{\;
Z_{G,[\omega]}(\Sigma_\Gamma,f)=\lim_{N_{\min}\rightarrow\infty}\frac{\CZ(\Gamma,\{h\};|\psi\rangle)}{\CZ(\Gamma,\{1\};|\psi\rangle)}
\;}
\label{eq:ratio}
\end{equation}
where in the denominator all the labels are set to the identity element. The ratio in (\ref{eq:ratio}) is the signal $\CR$ of
Eq.~\eqref{eq:intro-signal}. In the language of \cite{DelZotto:2026dkg},
(\ref{eq:main-result}) is the $G$-refined form of Conjecture ELD for
injective MPS: the non-universal factor is a product of local
contributions, one factor $\mathrm{Tr}[(r\ell)^{k_v}]$ for each vertex of
$K_\Gamma$, and it is independent of the $G$-bundle, which is why it
cancels. Section~\ref{sec:signals} explains why this normalization is the
right one for arbitrary states and any number of parties, and formulates
the corresponding conjectures in all dimensions.

Finally, for the graphs $\Gamma_g$ of Section \ref{sec:multi-invariants-and-2-manifolds} one has $n=2g+1$ and three vertices with $k_v=2g+1$, so that the non-universal factor in (\ref{eq:main-result}) is $(\mathrm{Tr}\,\varrho_{\text{half}}^{\,2g+1})^3$. Combining (\ref{eq:ratio}) with Section \ref{sec:partition functions from Hopf}, the $G$-refined multi-invariants of the graphs $\Gamma_{g_i}$, with the flat bundles determined by the commutator decompositions (\ref{eq: x as a product}) of the generators of $H_2(BG,\DZ)$ via (\ref{eq:labels-from-standard-generators}) and (\ref{eq:last-label}), determine the class $[\omega]$ of the SPT completely, using $2g_i+1$ copies of the ground state each.

Let us also verify that the orientation of $\Sigma_\Gamma$ fixed in Section \ref{sec:replica-network} agrees with the one used in Section \ref{sec:single-party-gauge}. For the graph $\Gamma_g$ in the gauge (\ref{eq:single-party-gauge}), the polygon $P_v$ dual to the central vertex of the $(4g+2)$-gon has trivial weight, while the counterclockwise traversals of the two other polygons, bounded by the $\B\G$ and the $\R\G$ cycles, both visit the replicas in the increasing order of the labels, that is, they are the traversals chosen in Section \ref{sec:single-party-gauge}, so that their weights (\ref{eq:polygon-weight}) are the phases of $\rho(y_1)\rho(y_2)\cdots\rho(y_{2g+1})$ and of $\rho(y_1)^{-1}\rho(y_2)^{-1}\cdots\rho(y_{2g+1})^{-1}$, respectively. Since the phase of $\rho(y_{2g+1})$ cancels in the product, it can be chosen such that the first matrix is the identity, and the product of the two weights is then the phase of $\rho(y_1)\cdots\rho(y_{2g})\,\rho(y_1)^{-1}\cdots\rho(y_{2g})^{-1}$, that is, the evaluation on the relator (\ref{eq:polygon-relation}) rather than on its inverse. Therefore the ratio (\ref{eq:ratio}) for the bundles of Section \ref{sec:single-party-gauge} equals $\langle\omega,x\rangle$ itself, and not its complex conjugate.

\section{Multi-invariants as $G$-refined entanglement signals}
 
\label{sec:signals}

In \cite{DelZotto:2026fpw,Gadde:2026sig}, a deep connection was uncovered between the long-distance TQFT description of the phase of a gapped lattice model and the genuine $(d+1)$-partite entanglement of its ground state. The parties are taken to be the $d+1$ regions of the spatial lattice obtained by stereographically projecting the facets of a $d$-simplex from its boundary $S^{d-1}$ onto $\mathbb{R}^{d-1}$. The starting point of this connection is the conjecture that the ground state admits an ``effective layer decomposition''. This means that we can understand the ground state as stacking of layers where each layer is a state and is characterized by the type of entanglement it carries. The nature of entanglement in a layer is correlated with how it is localized as exemplified below.
A layer that is localized at the boundary between the regions  $R_1$ and $R_2$ carries bi-partite entanglement between these regions. We add one dimensional ancillas for all other regions, so that even though it is effectively a bi-partite entangled state between region $R_1$ and $R_2$, formally it can be treated as $d+1$ partite state. Another example of a layer is the state that is localized at the common locus of regions $R_1$, $R_2$ and $R_3$ and hence carries tri-partite entanglement between them. What if there is a layer that carries entanglement between all the parties?  Such a layer cannot be localized because no point is common to all the regions. Hence such entanglement must be nonlocal or equivalently long-range. It is then natural to speculate that it is the entanglement properties of this layer that characterize the TQFT.

The effective layer decomposition conjecture of \cite{DelZotto:2026dkg}  formalizes this idea. In order to concretely characterize the TQFT, we would like to determine its partition function on a general manifold. A bipartite triangulation $\Gamma_M$ of a $d$ dimensional manifold $M$ determines a local unitary invariant ${\cal Z}(M_\Gamma;|\psi\rangle)$ of a $d+1$ partite state $|\psi\rangle$ with arbitrary local dimension. The associated multi-invariant is defined in \eqref{eq:multi-invariant}.  The effective layer decomposition conjecture states that ${\cal Z}(M_\Gamma)$ evaluated on the fully entangled layer is the partition function of the TQFT on $M$. In particular, it is independent of the triangulation and depends only on topology of $M$. In practice, it is difficult to decompose the state into layers because it may come with a local unitary transformation that scrambles all the layers together destroying manifest layer product structure. To tackle this problem, we construct a combination of multi-invariants which has the property that the contribution of all but the fully entangled layers cancels, and which reproduces ${\cal Z}(M_\Gamma;\cdot)$ on the fully entangled layer. This combination of multi-invariants is called a signal of genuine multipartite entanglement, or simply a signal for short. The statement that the signal evaluated on the ground state is the partition function of the TQFT on $M$ is the topological signal conjecture of \cite{DelZotto:2026dkg}.

\subsection{Symmetry-protected entanglement}

The partition function of an SPT phase on a manifold with a fixed flat symmetry background begs for a similar ``entanglement theoretic'' understanding. What entanglement property of the ground state, if any, is captured by the SPT phase partition function on a manifold with background? In what follows, we will explore this question. The answer is that it is not the ordinary genuine multipartite entanglement but rather ``symmetry-protected'' genuine multipartite entanglement. We make this precise below.

To define ordinary entanglement one needs only a state $|\psi\rangle \in {\cal H}$ where ${\cal H}$ admits a factorization into ``parties'' as ${\cal H}={\cal H}_1\otimes \ldots \otimes {\cal H}_q$. Broadly speaking, multipartite entanglement, $q$-partite in this case, characterizes the state up to local unitary transformation i.e. up to $U=U_1\otimes \ldots\otimes U_q$, where $U_a$ is a unitary transformation acting on ${\cal H}_a$. 

Symmetry-protected entanglement is a richer notion and consequently needs more structure for its description: in addition to ${\cal H}$ admitting a factorization into ``parties'', it also admits unitary action of a group $G$ that is also factored into parties unitarily. Representation of element $g$ on party $a$ is denoted as $u_a(g)$. Broadly, we define the symmetry-protected entanglement as a property of the state invariant under local unitary transformations that commute with $u_a(g)$. We call the group of such unitary transformations $LU_G$. 

To describe symmetry-protected genuine multipartite entanglement, we generalize the notion of a layer decomposition \cite{Gadde:2026sig} to states with symmetry. At each party \(a\), we restrict \(\mathcal H_a\) to the smallest \(G\)-invariant subspace containing the support of its reduced density matrix i.e. \(\operatorname{span}_{g\in G}u_a(g)\operatorname{supp}\varrho_a
\). A state \(|\psi\rangle\) admits a \(G\)-compatible layer decomposition if there exist factorizations
\[
\mathcal H_a=\bigotimes_{\lambda}\mathcal H_{a,\lambda},
\qquad
u_a(g)=\bigotimes_{\lambda}u_{a,\lambda}(g),
\]
with each \(u_{a,\lambda}\) an ordinary representation of \(G\) on \(\mathcal H_{a,\lambda}\), such that \(|\psi\rangle\) is \(LU_G\)-equivalent to a product of layer states \(\bigotimes_{\lambda}|\psi_\lambda\rangle\), where \(|\psi_\lambda\rangle\in\bigotimes_{a=1}^{q}\mathcal H_{a,\lambda}\).

More generally, one may choose a \(G\)-compatible layer decomposition of the form
\[
|\psi\rangle \sim_{LU_G}
|\psi_{\mathrm{gen}}\rangle\otimes\bigotimes_{\lambda}|\phi_\lambda\rangle,
\]
where each \(|\phi_\lambda\rangle\) is supported on a proper subset $I_\lambda$ of the parties. It is considered a $q$-partite layer by appending one-dimensional ancillas to the rest of the parties. We require each such layer to transform by a character
$\chi_\lambda$ under the diagonal action of $G$ on $I_\lambda$,
\begin{align}\label{eq:character_condition}
\left(\bigotimes_{a\in I_\lambda}u_{a,\lambda}(g)\right)
|\phi_\lambda\rangle=\chi_\lambda(g)|\phi_\lambda\rangle .
\end{align}
The remainder $|\psi_{\mathrm{gen}}\rangle$ may be
arbitrary.
We call \(|\psi_{\mathrm{gen}}\rangle\) a genuine \(q\)-partite remainder if no further entangled layer supported on a proper subset can be factored out of it by a \(G\)-compatible decomposition. A layerwise \(G\)-separable state is the one that admits a decomposition with trivial remainder.
Our broad conjecture then is that the ground state of an SPT phase admits an effective $G$-compatible decomposition and its partition function on manifolds with backgrounds is captured by the genuine \(q\)-partite remainder \(|\psi_{\mathrm{gen}}\rangle\). The precise version of the conjecture is developed in Section \ref{sec:response-conjecture}.

In the rest of the paper we will assume that $|\psi\rangle$ itself is an invariant ray i.e. $\otimes_{a=1}^q u_a(g)|\psi\rangle=\chi(g)|\psi\rangle$. Each \(\varrho_a\) then commutes with \(u_a(g)\), so the local space defined above is simply the Schmidt support \(\operatorname{supp}\varrho_a\) and also the character condition \eqref{eq:character_condition} on
each $|\phi_\lambda\rangle$ is automatic, and the remainder $|\psi_{\mathrm{gen}}\rangle$ is also
a $G$-invariant ray. Indeed, the $LU_G$ transformation preserves the $G$-invariance of the
full density matrix. Since the symmetry acts separately on each layer,
tracing out the other layers leaves a $G$-invariant reduced density
matrix. This is a rank-one projector because the state is a product
across layers, so its image carries a one-dimensional representation
of $G$. 

The unique ground state of an SPT phase is an invariant ray. Since \(U(g)=\bigotimes_a u_a(g)\) commutes with the Hamiltonian, \(U(g)|\psi_0\rangle\) is also a ground state. Uniqueness therefore gives the invariant ray condition $U(g)|\psi_0\rangle=\chi_0(g)|\psi_0\rangle$.

\subsection{Signals from symmetry enriched multi-invariants}

An $LU_G$ invariant ${\cal R}(|\psi\rangle)$ that is multiplicative under layer decomposition and which evaluates to $1$ on $|\phi_\lambda\rangle$ that is supported on a proper subset of the parties is called a signal of symmetry-protected genuine multipartite entanglement. It obeys
\begin{align}
  {\cal R}(|\psi\rangle)={\cal R}(|\psi_{\rm gen}\rangle).
\end{align}
In what follows we will construct such signals from symmetry enriched or  decorated multi-invariants. We define them below.

We use the conventions of \cite{DelZotto:2026dkg} for multi-invariants, extended to keep track of the background. The parties are labeled by the colors
\begin{equation}
\Dd:=\{0,1,\ldots,d\},\qquad \CH=\CH^{(0)}\otimes\cdots\otimes\CH^{(d)},
\label{eq:colors}
\end{equation}
with $d\geq2$. For the chain of Sections \ref{sec:1+1d SPTs and TQFTs}--\ref{sec:mps-multi-invariants}, $d=2$ and the colors $0,1,2$ are $\R,\G,\B$. A graph $\Gamma=\Gamma(\sigma_0,\ldots,\sigma_d)$ is specified by permutations $\sigma_\alpha\in S_n$, $\alpha\in\Dd$, where $n$ is the number of replicas \footnote{In \cite{DelZotto:2026dkg} the replica number is denoted by $r$, which here is the fixed point (\ref{eq:fixed-points}) of the transfer matrix.}. It has black vertices $\bullet i$ for the ket replicas and white vertices $\circ i$ for the bra replicas, $i=1,\ldots,n$, and an edge of color $\alpha$ between $\bullet i$ and $\circ\sigma_\alpha(i)$, cf. (\ref{eq:black-white-replicas}). Every edge $e$ is oriented from its white to its black endpoint and carries a label $h_e\in G$, as in Section  \ref{sec:single-party-gauge}; $h_{\alpha,i}$ is the label of the edge of color $\alpha$ at $\bullet i$. The $G$-enriched multi-invariant $\CZ(\Gamma,\{h\};|\psi\rangle)$ is 
\begin{equation}
\begin{aligned}
\CZ(\{\sigma\},\{h\};|\psi\rangle)
&=
\langle\psi|^{\otimes n}
\bigotimes_{c}
\sigma_c 
\left( \bigotimes_{a=1}^{n} \bigotimes_{c} U_c(h_{c,a})\right)
|\psi\rangle^{\otimes n}.
\end{aligned}
\end{equation}
with $c$ running over $\Dd$, and
\begin{equation}
\CZ(\Gamma;|\psi\rangle):=\CZ(\Gamma,\{1\};|\psi\rangle)
\label{eq:undecorated}
\end{equation}
is the undecorated multi-invariant (\ref{eq:multi-invariant}). The key property of decorated multi-invariants is that they are invariant under $LU_G$. They are multiplicative under the disjoint union of decorated graphs,
\begin{align}
&\CZ((\Gamma,\{h\})\sqcup(\Gamma',\{h'\});|\psi\rangle)\notag\\
&=\CZ(\Gamma,\{h\};|\psi\rangle)\,\CZ(\Gamma',\{h'\};|\psi\rangle),
\label{eq:multiplicativity-graphs}
\end{align}
and also under layer decomposition. It is useful to define gauge transformation acting on $d+1$ edges adjacent to the vertices $\bullet i$ and $\circ i$ respectively as
\begin{align}\label{eq:general_gauge}
  h_e\to h_e g_{\bullet i}, \qquad h_e\to g_{\circ i}^{-1} h_e.
\end{align}
They amount to acting with $U(g_{\bullet i})$ on the ket replica $i$ and with $U(g_{\circ i})^\dagger$ on the bra replica $i$, respectively. 
Under the vertex transformations \eqref{eq:general_gauge}, the symmetry acts diagonally on each replica of the state. Since \(|\psi\rangle\) transforms by the character \(\chi_\psi\), the decorated multi-invariant obeys
\[
\mathcal Z(\Gamma,\{h'\};\psi)=
\frac{\prod_i\chi_\psi(g_{\bullet i})}
     {\prod_i\chi_\psi(g_{\circ i})}
\,\mathcal Z(\Gamma,\{h\};\psi).
\]
To construct a signal, we ask when these transformations can remove all symmetry insertions seen by a layer supported on a proper subset \(I\) of the parties.

Let $|\phi_\lambda\rangle$ be a layer supported on $I\subsetneq\Dd$. Its \textit{restricted contraction} $\CZ((\Gamma,\{h\})|_I;|\phi_\lambda\rangle)$ is defined as in (\ref{eq:g-refined-multi-invariant}), with only the parties in $I$ contracted, according to the permutations $\sigma_\alpha$ with $\alpha\in I$, and with the operators $u_{\alpha,\lambda}(h_{\alpha,i})$ inserted. The replicas are then connected only through the edges of colors in $I$, so that the contraction factorizes over the components,
\begin{equation}
\CZ((\Gamma,\{h\})|_I;|\phi_\lambda\rangle)=\prod_{Q\in\pi_0(\Gamma|_I)}\CZ(Q,\{h\}|_Q;|\phi_\lambda\rangle).
\label{eq:lower-partite-factorization}
\end{equation}
This is the $G$-refined form of the lower-partite factorization of \cite{DelZotto:2026dkg}: a layer on $I$ sees the decorated graph only through the decorated components of $\Gamma|_I$. We call a decoration \emph{admissible} if its restriction to every
such component is pure gauge. Equivalently, for each choice of color
$c$, there is a gauge in which only the edges of color $c$ carry
nonidentity labels. Indeed, deleting $c$ leaves a proper set of
colors, and every proper set omits at least one color.

For an admissible decoration we can also impose the gauge condition
$[h_\alpha]=1$ for every color $\alpha$, where
$[h_\alpha]:=\prod_{i=1}^n[h_{\alpha,i}]\in G_{\rm ab}$.
To see this, consider any two colors $\alpha$ and $\beta$. Since
$d\geq 2$, they form a proper subset of the colors, so the holonomy
around each alternating cycle is trivial. Upon abelianization, the
products of the $\alpha$- and $\beta$-labels on each cycle are equal.
Multiplying over the cycles gives $[h_\alpha]=[h_\beta]$.
A gauge transformation at one black vertex multiplies every color
product by the same class in $G_{\rm ab}$, which we can choose to be
the inverse of their common value. We call the gauge condition $[h_\alpha]=1$ for every color $\alpha$ 
\emph{balanced}.

We now show that an admissible decoration in a balanced gauge is
invisible to every layer $|\phi_\lambda\rangle$ supported on a proper
subset $I_\lambda$ of the parties. Choose a color $c\notin I_\lambda$.
By admissibility, there is a gauge transformation that moves all
nonidentity labels onto edges of color $c$. These insertions act
trivially on $|\phi_\lambda\rangle$.

It remains to check the phase acquired by the layer under this gauge
transformation. Choose any $\alpha\in I_\lambda$. Since the edges of
color $\alpha$ form a perfect matching, Eq.~\eqref{eq:general_gauge} gives
\[
\frac{[h'_\alpha]}{[h_\alpha]}
=\frac{\prod_i[g_{\bullet i}]}{\prod_i[g_{\circ i}]}
\qquad\text{in }G_{\rm ab}.
\]
The initial gauge is balanced, so $[h_\alpha]=1$. In the final gauge
every edge of color $\alpha$ has the identity label, so
$[h'_\alpha]=1$ as well. Evaluating this identity in the character
$\chi_\lambda$ shows that the gauge transformation contributes unit
phase. Hence
\[
\CZ(\Gamma,\{h\};|\phi_\lambda\rangle)
=\CZ(\Gamma;|\phi_\lambda\rangle).
\]

\begin{theorem}[Symmetry-protected entanglement signal]
\label{thm:cancellation}
Let $\Gamma$ be a $q$-colored replica graph with $q\geq 3$, and let
$\{h\}$ be an admissible decoration in a balanced gauge. For a
$G$-invariant ray $|\psi\rangle$, define
\begin{equation}
\CR(\Gamma,\{h\};|\psi\rangle)
:=
\frac{\CZ(\Gamma,\{h\};|\psi\rangle)}
     {\CZ(\Gamma;|\psi\rangle)}
\label{eq:signal-ratio}
\end{equation}
whenever the denominator is nonzero. Then $\CR$ is a signal of
symmetry-protected genuine $q$-partite entanglement. It is invariant
under $LU_G$ and is multiplicative under $G$-compatible layer
decompositions. For every layerwise $G$-separable state $|\psi\rangle$, the decorated and undecorated contractions are equal. Consequently, $\CR$ equals
one whenever their common value is nonzero.
\end{theorem}

\begin{proof}
Both contractions in Eq.~\eqref{eq:signal-ratio} are invariant under
$LU_G$ and multiply under stacking of layers, so their ratio has the
same properties. By the single-layer identity above, each layer
$|\phi_\lambda\rangle$ supported on a proper subset of the parties
contributes the same factor to the numerator and denominator. These
factors therefore cancel, giving
\[
\CR(\Gamma,\{h\};|\psi\rangle)
=
\CR(\Gamma,\{h\};|\psi_{\mathrm{gen}}\rangle).
\]
For a layerwise $G$-separable state all layers can be chosen to have
proper support, and the ratio equals one.
\end{proof}

Let us revisit the example in our introduction in more details here. Consider three parties $A,B,C$ sharing one Bell pair
across each interface,
\begin{align}
|\psi_\triangle\rangle
&=|\Phi^+\rangle_{A_R B_L}\otimes
 |\Phi^+\rangle_{B_R C_L}\otimes
 |\Phi^+\rangle_{C_R A_L},
\notag \\
|\Phi^+\rangle&=\frac{|00\rangle+|11\rangle}{\sqrt{2}}.
\end{align}
This state is manifestly layerwise separable in the ordinary sense.
Let $G=\DZ_2\times\DZ_2$, and let its generators $a,b$
act on a right endpoint by $\rho(a)=X$ and $\rho(b)=Z$, and on a
left endpoint by the conjugate representation. Each Bell pair is
invariant under $\rho(g)\otimes\overline{\rho(g)}$. The two generators
act on each party by $X\otimes X$ and $Z\otimes Z$, which commute.
Thus each party carries an ordinary representation of $G$, even
though its individual endpoints carry projective representations. The decomposition into the three Bell pairs is therefore not
$G$-compatible, since the individual endpoints carry projective
representations of $G$.

Could a different choice of local factors give a $G$-compatible
layer decomposition into separable states? The state $|\psi_\triangle\rangle$ is the
three-interval fixed-point state of Section ~\ref{sec:mps-multi-invariants},
so its signal on the torus with holonomies $a,b$ is given exactly by
the projective commutator,
\[
\CR(\Gamma_1,\{h\};|\psi_\triangle\rangle)
=\frac{1}{2}\operatorname{Tr}(XZXZ)=-1.
\]
The signal theorem therefore rules out every $G$-compatible
decomposition into one- and two-party layers. In this sense the
three Bell pairs carry symmetry-protected genuine tripartite
entanglement.

\subsection{Symmetry-protected entanglement to symmetry-protected topological phase}
\label{sec:response-conjecture}
In Section ~\ref{sec:mps-multi-invariants}, we showed that for $d=2$ the
signal $\mathcal R(\Gamma,\{h\};|\psi\rangle)$ computes, in the
large-region limit, the SPT partition function on the surface
$M_\Gamma$ with the flat $G$-background specified by the edge labels
$\{h\}$. The signal theorem applies to any number of parties. This
suggests that in $d$ spacetime dimensions the corresponding
$(d+1)$-partite signal computes the SPT partition function on
$M_\Gamma$ in the same limit. We now formulate this conjecture and
relate it to effective layer decomposition.

Consider a gapped system on a spatial sphere $S^{d-1}$, with a finite
on-site unitary symmetry $G$ and a unique ground state
$|\psi_L\rangle$. We take the $d+1$ parties to be the regions
corresponding to the facets of a $d$-simplex. Each region has linear
size of order $L$, and we hold the prescription for assigning degrees
of freedom at the interfaces fixed as $L/\xi\to\infty$, where $\xi$
is the correlation length. We denote the partition function of the
infrared theory on a closed oriented $d$-manifold $M$ with a flat
$G$-bundle $f$ by $Z(M,f)$, and write $0$ for the trivial bundle.

\medskip
\noindent\textbf{$G$-refined topological signal conjecture ($G$-TS).}
Let $\Gamma$ be a $d$-GEM encoding $M_\Gamma$, and let $\{h\}$ be
edge labels representing a flat $G$-bundle $f$ in a balanced gauge.
If $Z(M_\Gamma,0)\neq 0$, then
\begin{equation}
  \lim_{L/\xi\to\infty}
  \CR(\Gamma,\{h\};|\psi_L\rangle)
  = \frac{Z(M_\Gamma,f)}{Z(M_\Gamma,0)} .
  \label{eq:conjecture}
\end{equation}
For a $G$-SPT phase, in the normalization $Z(M,0)=1$, the signal
therefore computes the SPT partition function itself. At $d=2$ this
is precisely Eq.~\eqref{eq:ratio}. The ratio also makes sense for a
symmetry-enriched topological order whenever its denominator is nonzero.

To give a physical interpretation of this conjecture, recall that no
point of the spatial sphere belongs to all $d+1$ regions. We therefore
expect the short-range entanglement near any interface or junction to
involve only the parties meeting there. This motivates an effective
$G$-compatible layer decomposition of the ground state, in the sense
of \cite{DelZotto:2026dkg}. A layer supported on a proper subset
$I$ of the parties contributes a factor for each connected component
of the restricted graph $\Gamma|_I$. A flat background restricts to
a pure gauge on each such component, since deleting any color confines
the component to the star of a vertex of the triangulation. By
Theorem~\ref{thm:cancellation}, the total contribution of a
$G$-compatible layer is then the same with and without the background
in a balanced gauge. We conjecture that the short-range contribution
to the ground-state multi-invariant has precisely this form.

\medskip
\noindent\textbf{$G$-refined effective layer decomposition conjecture ($G$-ELD).}
There are nonzero amplitudes $A_L(\gamma)$ associated with connected
colored graphs $\gamma$ on proper subsets of the $d+1$ colors. For
every fixed $\Gamma$ and every flat background $f$ represented in a
balanced gauge, the ground-state multi-invariant satisfies
\begin{align}
  \CZ(\Gamma,\{h\};|\psi_L\rangle)
    &= U_L(\Gamma)
       \left[Z(M_\Gamma,f)+O(e^{-cL/\xi})\right],
       \label{eq:conj-G-ELD}\\
  U_L(\Gamma)
    &= \prod_\gamma
       A_L(\gamma)^{\#(\gamma,\Gamma)} .
       \nonumber
\end{align}
Here $c>0$, and $\#(\gamma,\Gamma)$ counts the occurrences of
$\gamma$ among the connected components of the proper-color
subgraphs of $\Gamma$. The same amplitude $A_L(\gamma)$ occurs
wherever that colored component appears, independently of the
ambient graph and of $f$. The decomposition is effective in the
sense that it is the multi-invariants that factorize in the
large-region limit, not necessarily the ground state itself. The contribution of the genuine
$(d+1)$-partite remainder is identified with $Z(M_\Gamma,f)$.

Conjecture $G$-ELD immediately gives Eq.~\eqref{eq:conjecture},
since the decorated and undecorated contractions of the same graph
have the same factor $U_L(\Gamma)$. It also gives the general
residue-cancellation form of Conjecture $G$-TS. Write
$R(\Gamma)=\sum_\gamma\#(\gamma,\Gamma)\,\gamma$ for the
undecorated residue. For any finite collection of decorated graphs
$(\Gamma_i,\{h_i\})$ as above and integers $n_i$ satisfying
$\sum_i n_i R(\Gamma_i)=0$, we have
\begin{equation}
  \lim_{L/\xi\to\infty}
  \prod_i \CZ(\Gamma_i,\{h_i\};|\psi_L\rangle)^{n_i}
  = \prod_i Z(M_{\Gamma_i},f_i)^{n_i},
  \label{eq:conj-G-TS}
\end{equation}
provided $Z(M_{\Gamma_i},f_i)\neq0$ whenever $n_i<0$.
Indeed, the residue condition sets the net exponent of every
$A_L(\gamma)$ to zero. The backgrounds $f_i$ can therefore be
chosen independently. In particular, taking the same graph twice,
once with background $f$ and once with the trivial background,
cancels the residue for every $M_\Gamma$.

\section{Examples}

\label{sec:examples}

We now make the construction explicit for the three graphs in Figure  \ref{fig:graphs for sphere and torus}.  We work in the single-party gauge (\ref{eq:single-party-gauge}), so that only the green edges are labelled, and use the correspondence (\ref{eq:labels-from-standard-generators})--(\ref{eq:last-label}) between these labels and the holonomies of the flat $G$-bundle.  In every example the partition function is obtained from the ratio (\ref{eq:ratio}).

\subsection{The two-sphere}

\label{sec:example-sphere}

For $g=0$ the graph $\Gamma_0$ is the left graph in Figure  \ref{fig:graphs for sphere and torus}.  It has one black and one white vertex, and all three permutations are the identity in $S_1$:
\begin{equation}
n=1,
\qquad
\sigma_{\R}=\sigma_{\G}=\sigma_{\B}=\mathrm{id}.
\label{eq:sphere-example-permutations}
\end{equation}
The two graph vertices represent the two oppositely oriented triangles in the triangulation of $S^2$.  The three edges of $\Gamma_0$ specify the pairwise identifications of their three sides. In the single-party gauge the red and blue labels are the identity, while the green edge has label $y_1$.  The $\R\G$ and $\B\G$ subgraphs are both two-edge cycles.  Their flatness conditions are identical and give
\begin{equation}
y_1=1.
\label{eq:sphere-example-flatness}
\end{equation}
This is the graph description of the fact that $\pi_1(S^2)$ is trivial and hence that $S^2$ admits only the trivial flat $G$-bundle.  For a normalized state, the corresponding multi-invariant is therefore
\begin{equation}
\begin{aligned}
\CZ(\Gamma_0,\{1\};|\psi\rangle)
&=
\langle\psi|U_{\G}(1)|\psi\rangle
=
\langle\psi|\psi\rangle
=1.
\end{aligned}
\label{eq:sphere-example-multi-invariant}
\end{equation}

The same conclusion follows by specializing the argument of Section
\ref{sec:large-size-limit}.  The graph $\Gamma_0$ gives a triangulation with
two triangles, one black and one white, and three vertices.  These vertices
correspond to the $\R\B$, $\B\G$, and $\R\G$ two-colored cycles.  Each cycle
has length two, so only two triangles meet at each vertex and $k_v=1$ in
Figure  \ref{fig:mps-replica} and (\ref{eq:vertex-loop}). Figure  \ref{fig:mps-replica} (a) now has one ket MPS and one bra MPS.
All three sides are glued directly between them.  Since the only green label
is $y_1=1$, every symmetry string is the identity.  Thus Figure  \ref{fig:mps-replica} (b) contains
no non-trivial endpoint matrix $\rho(h)^{\pm1}$.  In the large-size limit,
each of the three transfer-matrix ladders is replaced by one cap $r$, one cup
$\ell$, and its power of $\lambda$. Figure  \ref{fig:mps-replica} (c) therefore splits into the three one-factor loops shown below.
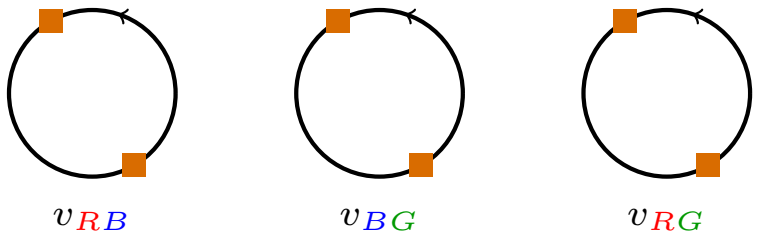
\begin{center}
\begin{tikzpicture}[
  scale=0.95,
  loop/.style={line width=0.8pt,
    postaction={decorate,decoration={markings,
      mark=at position 0.2 with {\arrow[scale=0.65]{>}}}}},
  rbox/.style={rectangle,fill=orange!85!black,minimum size=4.5pt,
    inner sep=0pt},
  lbox/.style={rectangle,fill=orange!85!black,
    minimum size=4.5pt,inner sep=0pt},
  every node/.style={font=\scriptsize}]
\foreach \x/\lab in {-2.0/$v_{\R\B}$,0/$v_{\B\G}$,2.0/$v_{\R\G}$} {
  \begin{scope}[shift={(\x,0)}]
  \draw[loop] (0.58,0) arc (0:360:0.58);
  \node[rbox] at (120:0.58) {};
  \node[lbox] at (300:0.58) {};
  \node at (0,-0.88) {\lab};
  \end{scope}
}
\end{tikzpicture}
\end{center}
Equation (\ref{eq:fixed-points}) fixes $\mathrm{Tr}(r\ell)=1$, so
(\ref{eq:main-result}) reduces to
$\CZ(\Gamma_0,\{1\};|\psi\rangle)=\lambda^L(1+O(e^{-N_{\min}/\xi}))$.  Normalizing the state
therefore gives $1$, in agreement with
(\ref{eq:sphere-example-multi-invariant}). 

\subsection{The two-torus}
\label{sec:example-torus}

For $g=1$ the graph $\Gamma_1$ is the middle graph in Figure  \ref{fig:graphs for sphere and torus}.  The three replicas and their contractions are
\begin{equation}
\begin{aligned}
n&=3,
&\sigma_{\R}&=(1\,3\,2),
&\sigma_{\G}&=\mathrm{id},
&\sigma_{\B}&=(1\,2\,3).
\end{aligned}
\label{eq:torus-example-permutations}
\end{equation}
Choose commuting elements $a,b\in G$ and define the flat bundle by sending the standard generators $A,B$ of $\pi_1(T^2)$ to $a,b$.  Thus
\begin{equation}
[a,b]=1.
\label{eq:torus-example-bundle-condition}
\end{equation}
Applying (\ref{eq:labels-from-standard-generators}) and (\ref{eq:last-label}) gives the labels displayed on the three pairs of opposite sides of the oriented hexagon in Figure  \ref{fig:coned-hexagon}:
\begin{equation}
y_1=ab^{-1},
\qquad
y_2=b,
\qquad
y_3=a^{-1}.
\label{eq:torus-example-labels}
\end{equation}
The $G$-refined multi-invariant associated with this labelled graph is
\begin{equation}
\begin{aligned}
& \CZ(\Gamma_1,\{ab^{-1},b,a^{-1}\};|\psi\rangle)\\
&=
\langle\psi|^{\otimes3}
\bigotimes_{c\in\{\R,\G,\B\}}\sigma_c
\left(
\bigotimes_{i=1}^{3}U_{\G}(y_i)
\right)
|\psi\rangle^{\otimes3}.
\end{aligned}
\label{eq:torus-example-multi-invariant}
\end{equation}
Let us evaluate this using the general construction in Section~\ref{sec:large-size-limit}. The graph
$\Gamma_1$ has three black and three white vertices, so the triangulation
$K_{\Gamma_1}$ has six triangles. The triangulation has three vertices,
corresponding to the three two-colored cycles of $\Gamma_1$ with colors
$\R\B$, $\B\G$, and $\R\G$.  Six triangles meet at each vertex, so the
integer appearing in Figure  \ref{fig:mps-replica} and
(\ref{eq:vertex-loop}) is $k_v=3$ for all three vertices. In the single-party gauge, panel (a) of Figure  \ref{fig:mps-replica}
simplifies as follows.  The symmetry action on all red and blue edges is
the identity, while the three green sides carry
$u(y_1)$, $u(y_2)$, and $u(y_3)$.  Applying
(\ref{eq:segment-symmetry}) gives panel (b): $u(y_i)$ is removed
and replaced at its two ends by $\rho(y_i)^{-1}$ and $\rho(y_i)$.  The
one-dimensional representation $\alpha$ produces no residual phase,
because its complete contribution is
\begin{equation}
\prod_{i=1}^{3}\alpha(y_i)^{N_{\G}}
=
\alpha(y_1y_2y_3)^{N_{\G}}
=1,
\label{eq:torus-example-alpha-cancellation}
\end{equation}
where $y_1y_2y_3=1$ is used. Next take $N_{\R},N_{\G},N_{\B}\gg\xi$.  Each ladder in panel (b) of
Figure  \ref{fig:mps-replica} is then replaced by a cap $r$, a cup $\ell$,
and a power of $\lambda$.  Panel (c) consequently separates into the
three loops shown in Figure  \ref{fig:torus-three-vertex-loops}.  Every loop
contains three cap boxes $r$ and three cup boxes $\ell$, alternating around
the circle.  

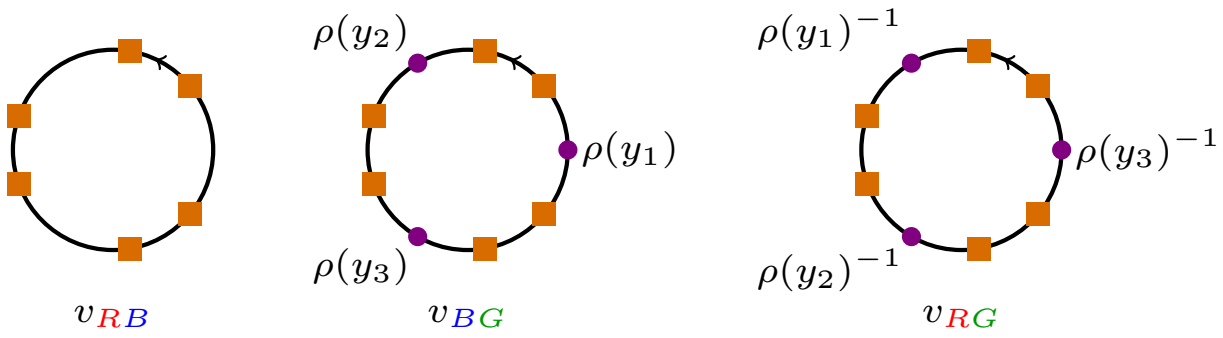
\begin{figure}[htbp!]
\centering
\begin{tikzpicture}[
  scale=0.92,
  loop/.style={line width=0.8pt,
    postaction={decorate,decoration={markings,
      mark=at position 0.18 with {\arrow[scale=0.65]{>}}}}},
  rbox/.style={rectangle,fill=orange!85!black,minimum size=4.5pt,
    inner sep=0pt},
  lbox/.style={rectangle,fill=orange!85!black,
    minimum size=4.5pt,inner sep=0pt},
  every node/.style={font=\scriptsize},
  every label/.style={font=\scriptsize,fill=white,inner sep=0.3pt}]
\begin{scope}[shift={(-2.55,0)}]
\draw[loop] (0.72,0) arc (0:360:0.72);
\foreach \a in {40,160,280} \node[rbox] at (\a:0.72) {};
\foreach \a in {80,200,320} \node[lbox] at (\a:0.72) {};
\node at (0,-1.2) {$v_{\R\B}$};
\end{scope}
\begin{scope}
\draw[loop] (0.72,0) arc (0:360:0.72);
\foreach \a in {40,160,280} \node[rbox] at (\a:0.72) {};
\foreach \a in {80,200,320} \node[lbox] at (\a:0.72) {};
\node[ins,label={0:$\rho(y_1)$}] at (0:0.72) {};
\node[ins,label={120:$\rho(y_2)$}] at (120:0.72) {};
\node[ins,label={240:$\rho(y_3)$}] at (240:0.72) {};
\node at (0,-1.2) {$v_{\B\G}$};
\end{scope}
\begin{scope}[shift={(3.55,0)}]
\draw[loop] (0.72,0) arc (0:360:0.72);
\foreach \a in {40,160,280} \node[rbox] at (\a:0.72) {};
\foreach \a in {80,200,320} \node[lbox] at (\a:0.72) {};
\node[ins,label={0:$\rho(y_3)^{-1}$}] at (0:0.72) {};
\node[ins,label={120:$\rho(y_1)^{-1}$}] at (120:0.72) {};
\node[ins,label={240:$\rho(y_2)^{-1}$}] at (240:0.72) {};
\node at (0,-1.2) {$v_{\R\G}$};
\end{scope}
\end{tikzpicture}
\caption{The specialization of Figure  \ref{fig:mps-replica}(c) to the torus
graph $\Gamma_1$.  There is one loop for each of the three vertices of
$K_{\Gamma_1}$.  Starting at the rightmost violet insertion and following
the arrow gives the displayed order of the matrices.}
\label{fig:torus-three-vertex-loops}
\end{figure}
We now evaluate these three loops using
(\ref{eq:vertex-loop})--(\ref{eq:vertex-phase-def}).  The $\R\B$ cycle
contains only edges labelled by the identity.  On the $\B\G$ cycle, choose
the starting point that gives the first flatness
word $y_1y_2y_3$ since the orientation of the green edges is aligned with the counterclockwise traversal.  The $\R\G$ cycle gives the inverse of the second flatness word, namely
$y_3^{-1}y_1^{-1}y_2^{-1}=(y_2y_1y_3)^{-1}$ since the orientation of the green edges is opposite to the counterclockwise traversal.  Consequently the matrix parts
of the three loops are
\begin{equation}
\begin{aligned}
W_{\R\B}
&=\mathds{1}
=\phi_{\R\B}\mathds{1},\\
W_{\B\G}
&=\rho(y_1)\rho(y_2)\rho(y_3)
=\phi_{\B\G}\mathds{1},\\
W_{\R\G}
&=\rho(y_3)^{-1}\rho(y_1)^{-1}\rho(y_2)^{-1}
=\phi_{\R\G}\mathds{1}.
\end{aligned}
\label{eq:torus-example-three-loop-matrices}
\end{equation}
Each equality to a scalar follows because the corresponding group word is
the identity.  The complete value of
the loop at $v$ is therefore
$\phi_v\mathrm{Tr}[(r\ell)^3]$, as in
(\ref{eq:vertex-loop}). We have 
\begin{equation}
\begin{aligned}
\phi_{\R\B}\phi_{\B\G}\phi_{\R\G}\,\mathds{1}
&=W_{\B\G}W_{\R\G}\\
&=\rho(y_1)\rho(y_2)\rho(y_3)
  \rho(y_3)^{-1}\rho(y_1)^{-1}\rho(y_2)^{-1}\\
&=\rho(y_1)\rho(y_2)\rho(y_1)^{-1}\rho(y_2)^{-1}\\
&=\rho(a)\rho(b)\rho(a)^{-1}\rho(b)^{-1} \\
&=\frac{\omega(a,b)}{\omega(b,a)}\,\mathds{1}.
\end{aligned}
\label{eq:torus-example-loop-product}
\end{equation}
Therefore, the torus partition function is 
\be
\lim_{N_{\min}\rightarrow\infty} \frac{\CZ(\Gamma_1,\{ab^{-1},b,a^{-1}\};|\psi\rangle)}{\CZ(\Gamma_1,\{1\};|\psi\rangle)}= \frac{\omega(a,b)}{\omega(b,a)}~.
\ee

\subsection{The genus-two surface}
\label{sec:example-genus-two}

For $g=2$ the graph $\Gamma_2$ is the right graph in Figure  \ref{fig:graphs for sphere and torus}.  It uses five replicas with
\begin{equation}
\begin{aligned}
n&=5,
&\sigma_{\R}&=(1\,5\,4\,3\,2),
&\sigma_{\G}&=\mathrm{id},
&\sigma_{\B}&=(1\,2\,3\,4\,5).
\end{aligned}
\label{eq:genus-two-example-permutations}
\end{equation}
Choose four elements $a_1,b_1,a_2,b_2\in G$ obeying
\begin{equation}
[a_1,b_1][a_2,b_2]=1.
\label{eq:genus-two-example-bundle-condition}
\end{equation}
They specify the homomorphism $\pi_1(\Sigma_2)\rightarrow G$ and hence the $G$-bundle.  Equations (\ref{eq:labels-from-standard-generators}) and (\ref{eq:last-label}) give
\begin{equation}
\begin{aligned}
y_1&=a_1b_1^{-1}a_2,
&y_2&=a_2^{-1}b_1,
&y_3&=a_2b_2^{-1},\\
y_4&=b_2,
&y_5&=(a_1a_2)^{-1}.
\end{aligned}
\label{eq:genus-two-example-labels}
\end{equation}
The labels are assigned to the five pairs of opposite sides of the decagon in Figure  \ref{fig:genus-two-bundle-example}.  The green edges cross these sides and carry the only non-trivial symmetry insertions.

\begin{figure}[htbp!]
\centering
\begin{tikzpicture}[scale=0.88, every node/.style={font=\scriptsize}]
\foreach \s in {0,...,9} \coordinate (P\s) at (90+36*\s:1.75);
\coordinate (P10) at (P0);
\coordinate (O) at (0,0);
\foreach \s in {0,...,9} \draw[black, line width=0.45pt] (O) -- (P\s);
\draw[black, line width=0.45pt] (P0) -- (P1) -- (P2) -- (P3) -- (P4) -- (P5) -- (P6) -- (P7) -- (P8) -- (P9) -- cycle;
\foreach \s/\lab in {0/$y_5$,1/$y_4$,2/$y_3$,3/$y_2$,4/$y_1$,5/$y_5$,6/$y_4$,7/$y_3$,8/$y_2$,9/$y_1$} {
  \pgfmathtruncatemacro{\sn}{\s+1}
  \node at ($(P\s)!0.5!(P\sn)+(108+36*\s:0.34)$) {\lab};
}
\foreach \s in {0,...,9} \coordinate (C\s) at (108+36*\s:0.96);
\foreach \s/\sn in {0/1,2/3,4/5,6/7,8/9} \draw[gemR] (C\s) -- (C\sn);
\foreach \s/\sn in {1/2,3/4,5/6,7/8,9/0} \draw[gemB] (C\s) -- (C\sn);
\foreach \s in {0,...,9} \draw[gemG] (C\s) -- (108+36*\s:1.78);
\foreach \s in {0,2,4,6,8} \node[gemb] at (C\s) {};
\foreach \s in {1,3,5,7,9} \node[gemw] at (C\s) {};
\end{tikzpicture}
\caption{The decagon for $\Sigma_2$, analogous to the hexagon in Figure  \ref{fig:coned-hexagon}.  Opposite sides carrying the same label are identified.  The colored dual graph is $\Gamma_2$; in the single-party gauge its red and blue edges have label $1$, while the green edges carry the labels (\ref{eq:genus-two-example-labels}).}
\label{fig:genus-two-bundle-example}
\end{figure}
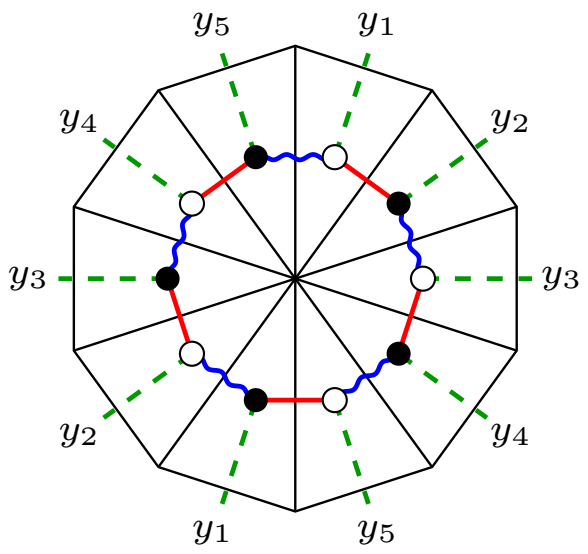
The $G$-refined multi-invariant associated with this labelled graph is
\begin{equation}
\begin{aligned}
& \CZ(\Gamma_2,\{y_i\};|\psi\rangle)\\
&=
\langle\psi|^{\otimes5}
\left(
\bigotimes_{c\in\{\R,\G,\B\}}\sigma_c
\right)\times
\left(
\bigotimes_{i=1}^{5}U_{\G}(y_i)
\right)
|\psi\rangle^{\otimes5}.
\end{aligned}
\label{eq:genus-two-example-multi-invariant}
\end{equation}

Let us evaluate the multi-invariant using the MPS construction of Section \ref{sec:large-size-limit}.  The graph $\Gamma_2$ has five black and
five white vertices, so $K_{\Gamma_2}$ has ten triangles.  It has three vertices, corresponding to the
$\R\B$, $\B\G$, and $\R\G$ two-colored cycles.  Each cycle now has length
ten, so $k_v=5$ at all three vertices.
In Figure  \ref{fig:mps-replica} (a), only the five green sides carry
non-trivial symmetry actions, namely $u(y_i)$ for $i=1,\ldots,5$.  Figure  \ref{fig:mps-replica} (b), obtained from (\ref{eq:segment-symmetry}), has the corresponding pairs
$\rho(y_i)^{-1}$ and $\rho(y_i)$ at the ends of those sides.  The
$\alpha$-factor contribution is trivial:
\begin{equation}
\prod_{i=1}^{5}\alpha(y_i)^{N_{\G}}
=
\alpha(y_1y_2y_3y_4y_5)^{N_{\G}}
=1,
\label{eq:genus-two-example-alpha-cancellation}
\end{equation} 
Replacing every ladder by
its cap and cup as in panel (c) gives the three loops in Figure 
\ref{fig:genus-two-three-vertex-loops}; each has five separate cap boxes $r$
and five separate cup boxes $\ell$.
\begin{figure}[htbp!]
\centering
\begin{tikzpicture}[
  scale=0.9,
  loop/.style={line width=0.8pt,
    postaction={decorate,decoration={markings,
      mark=at position 0.17 with {\arrow[scale=0.62]{>}}}}},
  rbox/.style={rectangle,fill=orange!85!black,minimum size=4.1pt,
    inner sep=0pt},
  lbox/.style={rectangle,fill=orange!85!black,
    minimum size=4.1pt,inner sep=0pt},
  every node/.style={font=\scriptsize},
  every label/.style={font=\tiny,fill=white,inner sep=0.2pt}]
\begin{scope}[shift={(0,1.7)}]
\draw[loop] (0.55,0) arc (0:360:0.55);
\foreach \a in {24,96,168,240,312} \node[rbox] at (\a:0.55) {};
\foreach \a in {48,120,192,264,336} \node[lbox] at (\a:0.55) {};
\node at (0,-1.1) {$v_{\R\B}$};
\end{scope}
\begin{scope}[shift={(-1.7,-0.5)}]
\draw[loop] (0.72,0) arc (0:360:0.72);
\foreach \a in {24,96,168,240,312} \node[rbox] at (\a:0.72) {};
\foreach \a in {48,120,192,264,336} \node[lbox] at (\a:0.72) {};
\foreach \a/\i in {0/1,72/2,144/3,216/4,288/5}
  \node[ins,label={\a:$\rho(y_{\i})$}] at (\a:0.72) {};
\node at (0,-1.2) {$v_{\B\G}$};
\end{scope}
\begin{scope}[shift={(1.9,-0.5)}]
\draw[loop] (0.72,0) arc (0:360:0.72);
\foreach \a in {24,96,168,240,312} \node[rbox] at (\a:0.72) {};
\foreach \a in {48,120,192,264,336} \node[lbox] at (\a:0.72) {};
\foreach \a/\i in {0/5,72/1,144/2,216/3,288/4}
  \node[ins,label={\a:$\rho(y_{\i})^{-1}$}] at (\a:0.72) {};
\node at (0,-1.2) {$v_{\R\G}$};
\end{scope}
\end{tikzpicture}
\caption{The specialization of Figure  \ref{fig:mps-replica}(c) to the
genus-two graph $\Gamma_2$.  Starting at the rightmost violet insertion and
following the arrow gives the matrix order.  The $\R\B$ loop has only
identity insertions.  The $\B\G$ loop carries
$\rho(y_1),\ldots,\rho(y_5)$ since the orientation of the green edges is aligned with the counterclockwise traversal, whereas the $\R\G$ loop
carries $\rho(y_5)^{-1},\rho(y_1)^{-1},\ldots,\rho(y_4)^{-1}$ since it is opposite in this case.}
\label{fig:genus-two-three-vertex-loops}
\end{figure}
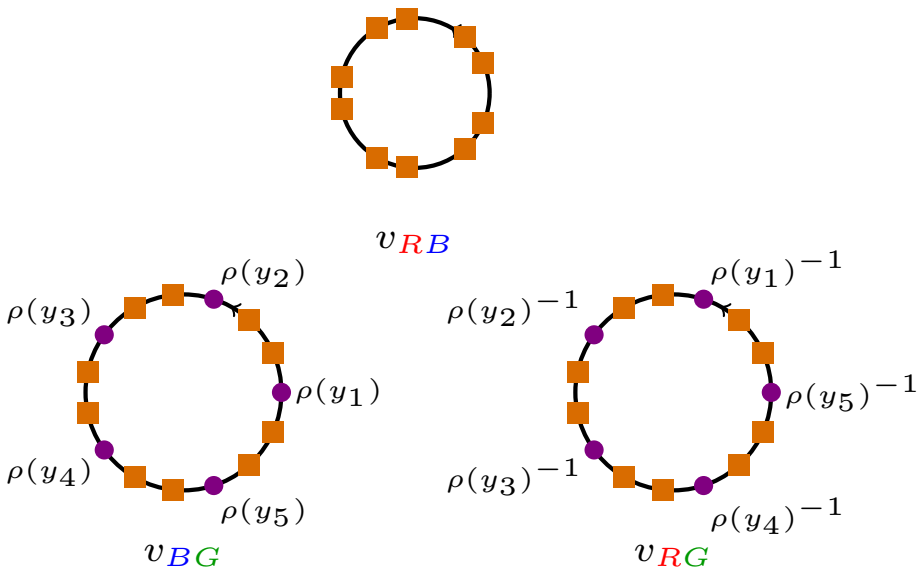

Again, the ten orange boxes on each loop are ten separate insertions.  The
five caps and five cups combine into
$\mathrm{Tr}[(r\ell)^5]$. The first flatness word fixes the $\B\G$ loop.  We have 
\begin{equation}
\begin{aligned}
W_{\R\B}
&=\mathds{1}=\phi_{\R\B}\mathds{1},\\
W_{\B\G}
&=\rho(y_1)\rho(y_2)\rho(y_3)\rho(y_4)\rho(y_5)
=\phi_{\B\G}\mathds{1},\\
W_{\R\G}
&=\rho(y_5)^{-1}\rho(y_1)^{-1}\rho(y_2)^{-1}
  \rho(y_3)^{-1}\rho(y_4)^{-1}\\
&=\phi_{\R\G}\mathds{1}.
\end{aligned}
\label{eq:genus-two-example-three-loop-matrices}
\end{equation}
Multiplying the three equations cancels the two endpoint matrices belonging
to the green edge labelled by $y_5$. We have
\begin{equation}
\begin{aligned}
\phi_{\R\B}\phi_{\B\G}\phi_{\R\G}\,\mathds{1}
&=W_{\B\G}W_{\R\G}\\
& =  \rho(a_1)\rho(b_1)\rho(a_1)^{-1}\rho(b_1)^{-1}\\\quad & \times \rho(a_2)\rho(b_2)\rho(a_2)^{-1}\rho(b_2)^{-1}~,
\end{aligned}
\label{eq:genus-two-example-y-polygon-weight}
\end{equation}
where in the last equality we used the relation between $y_i$ and $a_i$. It is useful to introduce $c_i=[a_i,b_i]$ and
\begin{equation}
\kappa_\omega(a,b)
=
\frac{
\omega(a,b)\omega(ab,a^{-1})
\omega(aba^{-1},b^{-1})
}{
\omega(a,a^{-1})\omega(b,b^{-1})
}.
\label{eq:genus-two-example-kappa}
\end{equation}
Repeated use of (\ref{eq:projective-rep}) gives
\begin{equation}
\rho(a)\rho(b)\rho(a)^{-1}\rho(b)^{-1}
=
\kappa_\omega(a,b)\rho([a,b]).
\label{eq:genus-two-example-one-commutator}
\end{equation}
Therefore, the genus-2 partition function is 
\be
\lim_{N_{\min}\rightarrow\infty} \frac{\CZ(\Gamma_2,\{y_i\};|\psi\rangle)}{\CZ(\Gamma_2,\{1\};|\psi\rangle)}= \kappa_\omega(a_1,b_1)\kappa_\omega(a_2,b_2)\omega(c_1,c_2)~.
\ee
As shown in Section \ref{sec: Moravec}, this partition function along with the $T^2$ partition function, for specific choices of $a_i$ and $b_i$, can be used to distinguish all SPTs for the Moravec group. 

\section{Conclusion}

\label{sec:conclusion}

We showed that for a given finite group $G$, the SPT protected by this group and its corresponding IR invertible TQFT are completely determined by their partition functions on a finite collection of 2-manifolds and symmetry backgrounds. We found the $G$-refined tripartite multi-invariants which determine these partition functions, giving a direct link between lattice observables and the complete gauge-invariant information in the IR invertible TQFT. More broadly, our results suggest a general strategy for extracting IR QFT data directly from a UV lattice model: identify a collection of closed manifolds, equipped with appropriate background fields, whose partition functions uniquely characterize the IR QFT.  Construct refined multi-invariants of the UV lattice state that reproduce these partition functions, where the topology of the closed manifold is captured by the permutations of the replicas and the background gauge fields are captured by insertions of lattice observables on the various parties involved. 

We hope to explore this direction further by applying this idea to other settings. The most immediate one is the conjecture $G$-ELD of Section \ref{sec:response-conjecture}, the symmetry-refined version of the effective layer decomposition of \cite{DelZotto:2026dkg}: the symmetry-enriched signals of Section \ref{sec:signals} are defined for any number of parties, their large-region limit is conjecturally the ratio $Z(M,f)/Z(M,0)$ of partition functions of any $G$-symmetric TQFT, invertible or not. The open problem is to establish the gauge covariance of the non-universal factors for general gapped ground states, where symmetric gates acting across a party boundary are not controlled by the cancellation theorem; symmetry-enriched topological orders, for which the normalization $Z(M,0)$ is nontrivial, are the natural testing ground. In particular, it will be interesting to understand the generalization of our construction to the case of time-reversal symmetries, as well as for fermionic 1+1d SPTs \cite{pollmann2012detection,Shiozaki:2016zjg}, which involves identifying the refined multi-invariants for 2-manifolds with additional geometric structures. It is also interesting to extend our framework to symmetry breaking phases and compare it with entanglement asymmetry which can be used to detect symmetry breaking \cite{Ares:2022koq,Benini:2025lav}. Moreover, it is intriguing to ask whether the generalised Hopf's formula for $H_n(BG,\DZ)$ \cite{brown1988hopf} can be used to identify a finite set of manifolds that detect SPTs in all dimensions. In particular, it would be interesting to consider the case of beyond-cohomology phases and simplicial DW phases \cite{Kapustin:2014tfa,Freed:2016rqq,Saito:2026mlh} (multi-invariants associated to graphs that are not manifolds are ideal candidates to distinguish the latter). Beyond invertible symmetries, it is an interesting open problem to understand how to use entanglement to detect SPTs protected by non-invertible symmetries \cite{Thorngren:2019iar,Seifnashri:2024dsd,Bhardwaj:2023idu,Lu:2025yru}. Yet another interesting generalization is to understand how lattice models leading to area-dependent QFTs like 2d Yang-Mills fit into this picture \cite{Migdal:1975zg,Runkel:2018uls}. Finally, a natural arena to explore is that of SPTs for generalized symmetries in higher dimensions and the corresponding symmetry-protected entanglement signals.

\section*{Acknowledgments} 

A.G. acknowledges the support of the Department of Atomic Energy, Government of India, under Project Identification No. RTI 4012. His work is also supported in part by the Infosys Endowment for the Study of the Quantum Structure of Spacetime. P.P. gratefully acknowledges the hospitality of Galileo Galilei Institute for Theoretical Physics during the workshop `Defects and Extended Excitations in Quantum Field Theory, Quantum Matter and Statistical Models', where part of this work was carried out. The work of R.R. is
supported by the UKRI Frontier Research Grant, underwriting the ERC Advanced
Grant ``Generalized Symmetries in Quantum Field Theory and Quantum Gravity". R.R. gratefully
acknowledges the hospitality of Galileo Galilei Institute for Theoretical Physics during the workshop `Defects and Extended Excitations in Quantum Field Theory, Quantum Matter and Statistical Models', St. John's College, Oxford during the workshop `Topological Families 2026', Kavli IPMU during the conference `Physics and Mathematics of Generalized Symmetry in QFT' and Kyushu University during an academic visit where part of this work was carried out. The work of MDZ is supported by the European
Union (ERC, HIGH, 101171852). Views and opinions expressed are, however, those
of the author(s) only and do not necessarily reflect those of the European Union
or the European Research Council. Neither the European Union nor the granting
authority can be held responsible for them. MDZ also acknowledges support by
the VR project grant No. 2023-05590, the VR Centre for Geometry and Physics
(VR grant No. 2022-06593), and the Simons Foundation International Grant for
the Simons Collaboration on Global Categorical Symmetries. 

\medskip

\textit{Use of AI}. AI assistants, Claude Fable 5.2 (Anthropic) and GPT-6 Astra (OpenAI), were employed in the preparation of this paper, for drafting and editing the text and the figures, for checking computations
and for verifying the internal consistency of the manuscript. Moreover, the concept of symmetry-protected multipartite entanglement was developed in consultation with these AI models. All results and their proofs were checked by the authors, who take full responsibility for the content.

\bibliographystyle{ytphys}
\bibliography{ref}

\clearpage

\appendix

\section{Generators of $H_2(BG,\mathds{Z})$ for the Moravec group}

\label{ap:Moravec}

In this appendix, we will show that one choice of generators of $H_2(BG,\DZ)$, for $G$ the Moravec group, is
\be
\tau= [g_1,g_5] ~,~ \gamma=[g_3,g_2][g_4,g_1]~.
\ee
Recall Hopf's formula (\ref{eq:hopf-formula})
\begin{equation}
H_2(BG,\DZ)
\cong
\frac{R\cap [F,F]}{[F,R]} .
\end{equation}
Clearly, both $[g_1,g_5]$ and $[g_3,g_2][g_4,g_1]$ are in $[F,F]$. To show that they are also in $R$, we note that $g_5$ is in the centre of $G$ (this can be checked using GAP). Therefore, $[g_1,g_5]=1$ implying $[g_1,g_5]\in R$. Moreover, we have $[g_3,g_2][g_4,g_1]=1$ implying $[g_3,g_2][g_4,g_1] \in R$. Therefore, both $[g_1,g_5]$ and $[g_3,g_2][g_4,g_1]$ are in $R\cap [F,F]$. To show that these are not in $[F,R]$, we will use the result that the exterior square of the group $G$ is given by \cite{miller1952second,brown1987van}
\be
G \wedge G \cong \frac{[F,F]}{[F,R]}.
\ee
where the isomorphism maps $[g_i,g_j]$ to $g_i \wedge g_j \in G \wedge G$. This isomorphism also implies that non-trivial elements in $G \wedge G$ are not in $[F,R]$. By computing  $G\wedge G$ in GAP, it can be checked that both $g_1 \wedge g_5$ and $(g_3\wedge g_2)(g_4\wedge g_1)$ are non-trivial in $G\wedge G$. Therefore, they are not in $[F,R]$. Moreover, they are distinct elements of $G \wedge G$. This shows that both $[g_1,g_5]$ and $[g_3,g_2][g_4,g_1]$ are distinct elements of $\frac{R\cap [F,F]}{[F,R]}$. By construction $[g_1,g_5]$ is induced from an abelian subgroup, the one generated by $g_1$ and $g_5$. By the result of \cite{moravec2012unramified} quoted in Section \ref{sec: Moravec}, the classes induced from abelian subgroups generate a proper subgroup of $H_2(BG,\DZ)\cong\DZ_2\times\DZ_2$, which therefore consists of the identity and $[g_1,g_5]$. Since $[g_3,g_2][g_4,g_1]$ is non-trivial and distinct from $[g_1,g_5]$, it is not in this subgroup. Therefore they can be chosen to be the two generators $\tau$ and $\gamma$ of $H_2(BG,\mathds{Z})$, respectively.


\end{document}